\documentclass[11pt,a4paper]{article}
\usepackage[T1]{fontenc}
\usepackage{lmodern}
\usepackage{amsmath,amssymb,bm,mathrsfs}
\usepackage{graphicx,subfigure,varwidth,booktabs}
\usepackage{cite,xcolor,indentfirst}
\usepackage[colorlinks=true,linkcolor=red,citecolor=blue,urlcolor=magenta]{hyperref}

\title{Images of Neutron Stars with Anisotropic Pressure under Thick Disk Illumination}
\author{Yu-Kang Wang$^{a}$\thanks{E-mail: yukang\_\_wang@163.com},\quad
	Chen-Yu Yang$^{b}$\thanks{E-mail: chenyuyang\_2024@163.com},\quad
	Xiao-Xiong Zeng$^{c}$\thanks{Corresponding author. E-mail: xxzengphysics@163.com}}
\date{}
\begin{document}
	\maketitle
	
	\begin{center}
		\small
		$^{a}$\textit{School of Material Science and Engineering, Chongqing Jiaotong University, Chongqing 400074, People's Republic of China}\\[3pt]
		$^{b}$\textit{Department of Mechanics, Chongqing Jiaotong University, Chongqing 400074, People's Republic of China}\\[3pt]
		$^{c}$\textit{College of Physics and Electronic Engineering, Chongqing Normal University, Chongqing 401331, People's Republic of China}
	\end{center}
	
	\begin{abstract}
		We investigate images of a spherically symmetric neutron star with anisotropic pressure. In this case, a geometrically thick accretion flow illuminates the compact object. We treat the stellar surface as a perfectly absorbing boundary and model the emitting plasma as a radially infalling, radiatively inefficient accretion flow. Using backward ray tracing and relativistic radiative transfer with thermal synchrotron emission and self-absorption, we calculate total intensity images and intensity profiles at $230\,\mathrm{GHz}$. We examine how the images depend on the stellar structure parameter $k$, the viewing inclination, and the angular dependence of the emissivity. Over the parameter range studied, the bright rim of the neutron star image lies near the apparent stellar limb. Its characteristic radius agrees with the impact parameter of a ray that grazes the surface. At fixed stellar radius, increasing $k$ raises the compactness and shifts both the rim and the peaks of the intensity profiles outward. At higher inclinations, foreground emission partially fills the central brightness depression, and the brightness varies more strongly around the ring. With a toroidal magnetic field, the angular dependence of synchrotron emission accentuates the upper and lower arcs and reduces the relative brightness of the left and right edges. We also compare the images with those of  the  equal mass black holes, and find the neutron star has a larger bright rim than the black hole. These results show how surface occultation, compactness, and the angular dependence of emission together shape the observed intensity distribution.
	\end{abstract}
	
	\thispagestyle{empty}
	\clearpage
	\tableofcontents
	\clearpage
	
	\section{Introduction}\label{sec1}
	
	Gas accreting onto a compact object can form a hot disk in which the matter orbits the central object and gradually spirals inward. Radiation from the disk makes the immediate surroundings of the object visible. Millimeter very long baseline interferometry (VLBI) has resolved compact structure on scales comparable to the gravitational radius in Sagittarius~A* (Sgr~A*) at the Galactic center and in the nucleus of the galaxy M87~\cite{Doeleman2008,Doeleman2012}. The Event Horizon Telescope (EHT) subsequently reconstructed ring-like images of M87* and Sgr~A* at $230\,\mathrm{GHz}$~\cite{EHTM87I,EHTM87IV,EHTSgrAI}. Calibrating the ring diameter with emission models yields an estimate of the angular gravitational radius, $GM/(c^2D)$, where $D$ is the source distance. This estimate can be compared with independent dynamical measurements~\cite{EHTM87VI,EHTSgrAVI}. Explaining which part of the ring is brightest and why faint emission persists at its center also requires knowing where the plasma emits and how far each ray travels through it~\cite{EventHorizonTelescope:2019pgp,EHTSgrAV,NarayanShadow2019,BronzwaerFalcke2021}.
	
	In Schwarzschild spacetime, the event horizon sets a geometric length scale against which the ring diameter can be compared~\cite{Schwarzschild1916,Synge1966,Claudel2001,PerlickTsupko2022}. In geometrized units, a black hole of mass $M$ has an unstable circular photon orbit at $r=3M$, with critical impact parameter $b_{\rm c}=3\sqrt{3}M$. Rays with impact parameters close to $b_{\rm c}$ can wind around the black hole near the photon sphere and form higher-order images that accumulate near the critical curve~\cite{Bozza2002,Johnson2020}. Direct emission can also produce a bright rim~\cite{Luminet1979,Falcke2000,GrallaHolzWald2019}. The inner edge of the emitting region, foreground material along the line of sight, and the boundary condition at the central object all affect the shape and depth of the central brightness depression~\cite{Chael2021,Vincent2021,BronzwaerFalcke2021}. Interpreting a finite-resolution image therefore requires identifying both the geometric critical curve and the location of the intensity peak.
	
	For a neutron star, its size is indicated by the  radius $R$. In a relativistic fluid, pressure and energy density jointly determine the stellar mass and radius~\cite{Tolman1939,OppenheimerVolkoff1939,LattimerPrakash2004,Baym2018}. Radio timing of massive pulsars constrains the admissible equations of state~\cite{Demorest2010,Antoniadis2013,OzelFreire2016}. Tidal information from the binary neutron star merger GW170817 constrains stellar radii~\cite{AbbottNS2018}, and fits to X-ray pulse profiles obtained by the Neutron Star Interior Composition Explorer (NICER) yield mass and radius estimates for PSR~J0030+0451 and PSR~J0740+6620~\cite{Riley2019,Miller2019,Riley2021,Miller2021}. In a spherically symmetric stellar model, a difference between the radial pressure $p_r$ and the tangential pressure $p_t$ changes the radial pressure gradient required for equilibrium~\cite{BowersLiang1974,HerreraSantos1997}. Pressure anisotropy can also affect stellar stability, rotation, and tidal response~\cite{Horvat2011,Silva2015,YagiYunes2015}.
	
	A stellar surface can emit radiation and occult emission from the far side of an accretion flow. Studies of surface hot spots show that gravitational light bending exposes part of the far side of the star to a distant observer, changing both the visible fraction of a spot and its pulse amplitude~\cite{Pechenick1983,Beloborodov2002,PoutanenBeloborodov2006,Poutanen2020,Bogdanov2019}. Wilkins showed that light bending also keeps part of the far side of an illuminated accretion disk visible~\cite{Wilkins2018}. La Placa et al. calculated iron K$\alpha$ emission lines for a disk partially occulted by the star and found that the line profile is sensitive to $M/R$~\cite{LaPlaca2020}. In real systems, thermal radiation from the stellar atmosphere and emission from the accretion boundary layer can supply additional photons along the line of sight and thereby affect comparisons with black holes~\cite{Potekhin2014,PophamSunyaev2001}.
	
	In a hot, geometrically thick accretion flow, the fraction of the observed radiation contributed by foreground plasma depends on the viewing inclination. Advection-dominated accretion solutions and radiatively inefficient accretion flow (RIAF) models provide a physical basis for such hot, thick flows~\cite{NarayanYi1994,NarayanYi1995,YuanNarayan2014}. Analyses of the spectrum and millimeter interferometric data of Sgr~A* show that the electron distribution and the flow velocity both affect the appearance of the inner region~\cite{YuanQuataertNarayan2003,Broderick:2010kx,Pu:2016qak}. Radiative calculations based on magnetohydrodynamic simulations show that the relative brightness of the disk and the outflow depends on the electron temperature and the magnetic field distribution~\cite{Noble2007,Moscibrodzka2016}. The temperature of the thermal electrons and the magnetic field strength set the characteristic synchrotron frequency~\cite{RybickiLightman1979,Mahadevan1996}. Even for an isotropic electron momentum distribution, the emissivity at a given frequency differs for rays parallel and perpendicular to the magnetic field. Synchrotron self-absorption has a corresponding angular dependence~\cite{Mahadevan:1996cc,Leung2011,Pandya2016}. EHT observations of polarized emission around the ring and polarized synchrotron ring models also illustrate the importance of field orientation for interpreting the images~\cite{EHTM87VII,EHTSgrAVII,narayan2021polarized}.
	
	Computing the observed specific intensity from the local emissivity requires weighting the contribution from each ray segment by the frequency shift and the optical depth between that segment and the observer. Null geodesic integration, covariant radiative transfer, and comparisons between independent codes provide the basis for these calculations~\cite{DexterAgol2009,Vincent2011,YounsiWuFuerst2012,Bronzwaer2018,Gold2020}. These methods have been applied in numerous imaging studies~\cite{Hou2024,ZhangGuo2024,HuangHotspots2024,HuangCoport2024,HouHuang2025,ZengSpherical2020,WangWangZeng2026,WangYangZeng2026,YangZengThin2026,YangZengThick2026}. In the presence of an ordered magnetic field, the same framework can describe polarized transfer~\cite{Dexter2016,Moscibrodzka2018}. In thin-disk polarization calculations, Feng et al. found that the strongly polarized regions of neutron star images are concentrated near the stellar surface~\cite{FengEtAl2026}.
	
	Solanki and Thakore derived an analytic neutron-star model with anisotropic pressure~\cite{SolankiThakore2021}. Matching the interior and exterior metrics relates the structure parameter $k$ directly to the compactness, $M/R=(1+k)/4$. At fixed $R$, this relation specifies how the stellar mass varies with $k$. When the self-gravity of the accretion flow is neglected, $M$ uniquely determines the spherically symmetric vacuum metric outside the star~\cite{Wald1984}. Stars with different internal pressure profiles can therefore produce identical images for the same $M$, $R$, exterior accretion flow, and radiative boundary condition at the surface. We study the images of the Solanki--Thakore model~\cite{SolankiThakore2021} illuminated by a RIAF and compare them with images of a black hole of the same mass. We assume radial infall and consider both angle-averaged thermal synchrotron emissivity and angle-dependent emissivity in a toroidal magnetic field, including the corresponding self-absorption in each case. We use backward ray tracing to compute $230\,\mathrm{GHz}$ total-intensity images and horizontal and vertical intensity profiles. We normalize each image to its own peak to compare peak positions and relative brightness around the ring. We model the stellar surface as perfectly absorbing and set its outgoing specific intensity to zero. Pixels within the apparent stellar limb can still receive radiation from foreground gas. Their residual intensity therefore probes the accretion flow traversed by each ray before it reaches the surface in backward tracing.
	
	The remaining structure is arranged as follows. Section~\ref{sec2} presents the analytic neutron star solution. Sections~\ref{sec3} and~\ref{sec4} describe the accretion flow and the treatment of thermal synchrotron radiative transfer, respectively. Section~\ref{sec5} compares total-intensity images and intensity profiles. Section~\ref{sec6} examines representative photon trajectories around the two types of compact object. Section~\ref{sec7} summarizes and discusses the results. Unless otherwise specified, we use geometrized units with $c=G=1$, where $c$ is the speed of light in vacuum and $G$ is Newton's gravitational constant. We adopt the metric signature $(-,+,+,+)$.
	
	\section{Analytic model of an anisotropic neutron star}\label{sec2}
	
	We adopt the static, spherically symmetric model of an anisotropic neutron star developed by Solanki and Thakore in 2021~\cite{SolankiThakore2021}. The model admits an analytic interior metric.
	
	\subsection{Static, spherically symmetric spacetime and the anisotropic stress--energy tensor}
	
	We write the interior metric of a static, spherically symmetric neutron star as
	\begin{equation}
		ds^2=-e^{\nu(r)}dt^2+e^{\lambda(r)}dr^2
		+r^2\left(d\theta^2+\sin^2\theta\,d\phi^2\right),
		\label{eq:interior-metric}
	\end{equation}
	where \(\nu(r)\) and \(\lambda(r)\) depend only on the radial coordinate \(r\). In a local orthonormal frame comoving with the static fluid, the stress--energy tensor of the anisotropic matter takes the form
	\begin{equation}
		T^{\mu}_{\ \nu}=\mathrm{diag}(-\rho,p_r,p_t,p_t),
		\label{eq:stress-energy}
	\end{equation}
	where \(\rho\), \(p_r\), and \(p_t\) denote the energy density, radial pressure, and tangential pressure, respectively. Models with anisotropic pressure date back to the work of Bowers and Liang on anisotropic fluid spheres~\cite{BowersLiang1974}. The anisotropy of the pressure  is given by
	\begin{equation}
		\Delta(r)=p_t(r)-p_r(r),
		\label{eq:anisotropy}
	\end{equation}
	with \(\Delta\neq0\) whenever the radial and tangential pressures differ. Matter anisotropy thus refers to the pressure difference in Eq.~\eqref{eq:anisotropy}. It should be stressed that in the imaging calculations below, isotropic and anisotropic emission refer to the angular distribution of the local emissivity, which is different from this.
	
	Substituting Eqs.~\eqref{eq:interior-metric} and~\eqref{eq:stress-energy} into the Einstein field equations gives
	\begin{align}
		8\pi\rho
		&=\frac{1-e^{-\lambda}}{r^2}
		+\frac{e^{-\lambda}\lambda'}{r},
		\label{eq:rho-einstein}\\
		8\pi p_r
		&=e^{-\lambda}\left(\frac{\nu'}{r}+\frac{1}{r^2}\right)
		-\frac{1}{r^2},
		\label{eq:pr-einstein}\\
		8\pi p_t
		&=e^{-\lambda} \left[ \frac{e^{\lambda} - 1}{r^2} + \frac{\nu''}{2} - \frac{\nu'}{4} (\lambda' - \nu') \right],
		\label{eq:pt-einstein}
	\end{align}
	where primes denote derivatives with respect to \(r\).
	
	\subsection{Analytic interior solution}
	
	To obtain a regular analytic interior solution, we choose the radial metric component~\cite{SolankiThakore2021}
	\begin{equation}
		e^{\lambda(r)}
		=\frac{1+r^2/R^2}{1-k r^2/R^2},
		\label{eq:lambda-ansatz}
	\end{equation}
	where \(R\) is the stellar radius and \(k\) is a dimensionless structure parameter. For \(k<1\), Eq.~\eqref{eq:lambda-ansatz} is regular throughout the stellar interior, \(0\leq r\leq R\). We close the field equations by specifying the radial pressure~\cite{SolankiThakore2021}
	\begin{equation}
		8\pi p_r(r)
		=\frac{p_0}{R^2}
		\frac{\left(1-k r^2/R^2\right)
			\left(1-r^2/R^2\right)}
		{\left(1+r^2/R^2\right)^2},
		\label{eq:radial-pressure}
	\end{equation}
	where \(p_0\) is a dimensionless parameter that sets the central pressure. At the center, the radial pressure is
	\begin{equation}
		p_r(0)=\frac{p_0}{8\pi R^2},
		\label{eq:center-pressure}
	\end{equation}
	and at \(r=R\) it satisfies the free-surface boundary condition \(p_r(R)=0\).
	
	Substituting Eqs.~\eqref{eq:lambda-ansatz} and~\eqref{eq:radial-pressure} into Eq.~\eqref{eq:pr-einstein} gives
	\begin{equation}
		\nu'(r)=
		\frac{r}{R^2}
		\left[ p_0\frac{1-r^2/R^2}{1+r^2/R^2}
		+\frac{1+k}{1-k r^2/R^2}\right],
		\label{eq:nu-prime}
	\end{equation}
	which integrates to
	\begin{equation}
		e^{\nu(r)}
		=C\left(1+\frac{r^2}{R^2}\right)^{p_0}
		\left(1-k\frac{r^2}{R^2}\right)^{-\frac{1+k}{2k}}
		\exp\left(-\frac{p_0r^2}{2R^2}\right),
		\label{eq:nu-solution}
	\end{equation}
	where \(C\) is an integration constant.
	Substituting Eq.~\eqref{eq:lambda-ansatz} into Eq.~\eqref{eq:rho-einstein} gives the energy density
	\begin{equation}
		8\pi\rho(r)
		=\frac{(1+k)(3+\frac{r^2}{R^2})}{R^2(1+\frac{r^2}{R^2})^2}.
		\label{eq:energy-density}
	\end{equation}
	The tangential pressure follows from Eq.~\eqref{eq:pt-einstein},
	\begin{equation}
		p_t(r)=\frac{e^{-\lambda(r)}}{32\pi}
		\left[2\nu''+\nu'^2-\nu'\lambda'
		+ \frac{4(e^{\lambda} - 1)}{r^2}\right],
		\label{eq:tangential-pressure}
	\end{equation}
	
	At the stellar center, Eq.~\eqref{eq:lambda-ansatz} gives
	\(e^{\lambda(0)}=1\), and Eq.~\eqref{eq:nu-solution} gives a finite value for the temporal metric coefficient. The interior metric coefficients are therefore regular at the center. Equations~\eqref{eq:lambda-ansatz}--\eqref{eq:tangential-pressure} fully specify the interior geometry and matter distribution adopted here.
	
	\subsection{Exterior spacetime and matching at the stellar surface}
	
	We neglect the self-gravity of the accretion flow. By Birkhoff's theorem~\cite{Wald1984,DeserFranklin2005}, the spherically symmetric vacuum exterior of the star, \(r\geq R\), is then described by the Schwarzschild metric~\cite{Schwarzschild1916},
	\begin{equation}
		ds^2=-\left(1-\frac{2M}{r}\right)dt^2
		+\left(1-\frac{2M}{r}\right)^{-1}dr^2
		+r^2\left(d\theta^2+\sin^2\theta\,d\phi^2\right),
		\label{eq:schwarzschild-exterior}
	\end{equation}
	where \(M\) is the total stellar mass. Continuity of the radial metric component at the surface, $r=R$, requires
	\begin{equation}
		\left(1-\frac{2M}{r}\right)^{-1}
		=e^{\lambda(R)}
		=\frac{2}{1-k}.
		\label{eq:mass-matching}
	\end{equation}
	The mass and radius therefore satisfy
	\begin{equation}
		M=\frac{1+k}{4}R.
		\label{eq:mass-radius}
	\end{equation}
	Continuity of the temporal metric component at \(r=R\) fixes the integration constant \(C\) in Eq.~\eqref{eq:nu-solution} through
	\begin{equation}
		C\,2^{p_0}(1-k)^{-\frac{1+k}{2k}}
		\exp\left(-\frac{p_0}{2}\right)
		=1-\frac{2M}{R}.
		\label{eq:c-matching}
	\end{equation}
	Solving for $C$ gives
	\begin{equation}
		C\,=\frac{1-k}{2}2^{-p_0}(1-k)^{\frac{1+k}{2k}}\exp\left(\frac{p_0}{2}\right).
	\end{equation}
	The resulting analytic metric for the stellar interior is
	\begin{multline}
		ds^2=-\left[2^{-1-p_0}(1-k)^{\frac{1+3k}{2k}}
		\left(1+\frac{r^2}{R^2}\right)^{p_0}
		\left(1-\frac{k r^2}{R^2}\right)^{-\frac{1+k}{2k}}
		\exp\left(\frac{p_0(R^2-r^2)}{2R^2}\right)\right]dt^2 
		+\\\frac{1+r^2/R^2}{1-k r^2/R^2}dr^2
		+ r^2\left(d\theta^2+\sin^2\theta\,d\phi^2\right),
	\end{multline}
	
	The pressure parameter $p_0$ enters only the $g_{tt}$ component of the interior metric. Both the exterior photon trajectories and the apparent size of the occulting stellar surface are independent of $p_0$. We therefore hold $p_0$ fixed and vary $k$ in our imaging calculations, adopting
	\begin{equation}
		R=12.6,
		\qquad p_0=0.09,
		\qquad k\in\{-0.25,-0.34,-0.44\},
		\label{eq:adopted-parameters}
	\end{equation}
	and compare viewing inclinations and angular emission patterns at each set of stellar parameters. At fixed radius, varying \(k\) changes both the total mass, through Eq.~\eqref{eq:mass-radius}, and the interior geometry. The differences in photon trajectories and intensity maps discussed below reflect the relation between the analytic interior solution and the exterior spacetime to which it is matched.
	
	\section{Accretion flow model}\label{sec3}
	
	We model the plasma around the neutron star and the Schwarzschild black hole as a radiatively inefficient accretion flow (RIAF)~\cite{Broderick:2010kx}. This model describes a hot, geometrically thick, optically thin flow that cools inefficiently. Analytic profiles specify the spatial distribution of electron density and temperature. Together with the flow velocity and magnetic field, these profiles determine the local radiative properties. RIAF models agree well with general relativistic magnetohydrodynamic (GRMHD) simulations and have successfully reproduced the overall image morphology of M87*~\cite{EventHorizonTelescope:2019pgp}. They are widely used in relativistic imaging studies of hot accretion flows around compact objects~\cite{WangWangZeng2026,YuanNarayan2014}. We use CGS units in this section.
	
	\subsection{Geometry of the accretion flow}
	\label{subsec:riaf-geometry}
	
	In terms of the spherical coordinates \((r,\theta,\phi)\), we define cylindrical coordinates relative to the equatorial plane by
	\begin{equation}
		\varpi=r\sin\theta,
		\qquad z=r\cos\theta,
		\label{eq:riaf-cylindrical-coordinates}
	\end{equation}
	where \(\varpi\) is the cylindrical radius and \(z\) is the height above the equatorial plane. The dimensionless aspect ratio \(\alpha\) sets the scale height of the flow~\cite{VincentThickDisks2022},
	\begin{equation}
		H(\varpi)=\alpha\varpi.
		\label{eq:riaf-scale-height}
	\end{equation}
	For \(\alpha\sim1\), the scale height is comparable to the cylindrical radius and the flow is geometrically thick. Following the thick-disk prescription of Ref.~\cite{WangWangZeng2026}, we set
	\begin{equation}
		\alpha=1.
		\label{eq:riaf-alpha}
	\end{equation}
	
	To write the profiles in a common form for both objects, we introduce a reference radius \(r_h\). For the black hole, \(r_h\) is the outer horizon radius. For the anisotropic neutron star, we use the stellar radius \(R\), so that
	\begin{equation}
		r_h=R.
		\label{eq:riaf-reference-radius}
	\end{equation}
	For the neutron star, \(r_h\) simply specifies the radius at which the density and temperature profiles are normalized.
	
	\subsection{Electron number density and temperature}
	
	In our RIAF model, the electron number density follows a radial power law modulated by a Gaussian vertical profile~\cite{VincentThickDisks2022},
	\begin{equation}
		n_e(r,\theta)=n_h
		\left(\frac{r_h}{r}\right)^2
		\exp\left[-\frac{z^2}{2(\alpha\varpi)^2}\right],
		\label{eq:riaf-electron-density}
	\end{equation}
	where \(n_h\) is the equatorial electron number density at the reference radius. Using Eq.~\eqref{eq:riaf-cylindrical-coordinates}, we obtain
	\begin{equation}
		n_e(r,\theta)=n_h
		\left(\frac{r_h}{r}\right)^2
		\exp\left[-\frac{r^2\cos^2\theta}
		{2\alpha^2r^2\sin^2\theta}\right].
		\label{eq:riaf-density-spherical}
	\end{equation}
	At fixed polar angle, the density falls as \(r^{-2}\). The Gaussian factor suppresses the density away from the equatorial plane. Most of the emission therefore originates in the dense equatorial region, although gas at greater heights also contributes.
	
	For the electron temperature, we adopt the radial power law of the same thick-disk model~\cite{VincentThickDisks2022},
	\begin{equation}
		\label{eq:riaf-electron-temperature}
		T_e(r)=T_h\left(\frac{r_h}{r}\right), 	
	\end{equation}
	where \(T_h\) is the electron temperature at the reference radius. The corresponding dimensionless electron temperature is
	\begin{equation}
		\Theta_e(r)=\frac{k_{\rm B}T_e(r)}{m_ec^2},
		\label{eq:dimensionless-electron-temperature}
	\end{equation}
	where \(k_{\rm B}\) is Boltzmann's constant and \(m_e\) is the electron mass.
	
	\subsection{Magnetic field parametrization}
	
	We express the rest-energy density of the fluid in terms of the electron number density as
	\begin{equation}
		\rho_m(r,\theta)=m_{p} c^{2} n_e(r,\theta),
		\qquad \rho_h=m_p c^{2} n_h,
		\label{eq:riaf-mass-density}
	\end{equation}
	where \(m_p\) is the proton mass and \(\rho_h\) is the rest-energy density at the reference radius. The dimensionless cold magnetization parameter $\sigma_0 = \frac{B^{2}}{\rho_h} = \frac{B^{2}}{n_{e}(m_{p}c^{2})}$ sets the field strength through
	\begin{equation}
		B(r,\theta)=B_h
		\left[\frac{n_e(r,\theta)}{n_h}\right]^{1/2},
		\qquad
		B_h=\left(\sigma_0\rho_h \right)^{1/2},
		\label{eq:riaf-magnetic-field}
	\end{equation}
	For the accretion disk model considered here, $\sigma_0\sim 0.1$~\cite{Pu:2016qak}. We consider both isotropic emission, given by Eq.~\eqref{eq:er-code-isotropic}, and anisotropic emission, given by Eq.~\eqref{eq:er-anisotropic-fitting}. In both cases we adopt
	\begin{equation}
		\sigma_0=0.1.
		\label{eq:riaf-magnetization}
	\end{equation}
	The magnetic field strength thus scales with the square root of the electron number density and decreases toward the outer parts of the flow. Equation~\eqref{eq:riaf-magnetic-field} provides a phenomenological prescription for the local field strength used in the electron emission model.
	
	\subsection{Four-velocity of the accretion flow}
	
	We assume radial infall from approximate rest at infinity, with constant energy per unit mass. In a static, spherically symmetric spacetime, the four-velocity takes the form
	\begin{equation}
		u^\mu=(u^t,u^r,0,0),
		\label{eq:riaf-infall-four-velocity}
	\end{equation}
	with
	\begin{equation}
		u^t=-g^{tt},
		\qquad
		u^r=-\sqrt{-(1+g^{tt})g^{rr}}.
		\label{eq:riaf-infall-components}
	\end{equation}
	The negative sign in the radial component describes inward motion. In the calculations, we evaluate \(g^{tt}\) and \(g^{rr}\) from the analytic neutron-star interior metric or the exterior Schwarzschild metric, according to the position of the ray. The motion of the flow thus reflects the spacetime geometry of the central object, including its behavior near the boundary.
	
	\section{Electron radiation model}
	\label{sec4}
	
	Section~\ref{sec3} specifies the electron number density, electron temperature, magnetic field, and fluid four-velocity in our RIAF model. To calculate the intensity of the accretion flow, we also need the emission and absorption coefficients and the radiative transfer equation. Starting from the thermal electron distribution in the local fluid frame, we derive the synchrotron emissivities for anisotropic and isotropic emission and then solve the transfer equation for the total specific intensity \(I_\nu\). Thermal synchrotron models for hot accretion flows are discussed in Refs.~\cite{Mahadevan1996,YuanNarayan2014,WangWangZeng2026}. In this section we use CGS units for the radiation coefficients, with $c$ the speed of light, $h$ Planck's constant, $e$ the elementary charge, and $k_B$ Boltzmann's constant.
	
	\subsection{Local fluid frame and thermal electron distribution}
	\label{subsec:er-local-frame}
	
	The accretion flow has four-velocity \(u^\mu\), normalized by \(u_\mu u^\mu=-1\). We define all local electron quantities in the fluid rest frame. The electron energy and speed satisfy
	\begin{equation}
		E_e=\gamma m_ec^2,
		\qquad
		\beta=\frac{v_e}{c}=\sqrt{1-\gamma^{-2}}.
		\label{eq:er-electron-energy}
	\end{equation}
	As in Eq.~\eqref{eq:dimensionless-electron-temperature}, the dimensionless electron temperature is
	\begin{equation}
		\Theta_e\equiv\frac{k_{\rm B}T_e}{m_ec^2}.
		\label{eq:er-thetae}
	\end{equation}
	The local thermal electrons follow a Maxwell--J\"uttner distribution~\cite{Juttner1911,Pandya2016},
	\begin{equation}
		N(\gamma)=
		\frac{n_e\gamma^2\beta}
		{\Theta_e K_2(\Theta_e^{-1})}
		\exp\left(-\frac{\gamma}{\Theta_e}\right),
		\qquad \gamma\geq1,
		\label{eq:er-mj}
	\end{equation}
	where \(K_2\) is the modified Bessel function of the second kind of order two. The distribution is normalized such that
	\begin{equation}
		\int_1^\infty N(\gamma)\,d\gamma=n_e
		\label{eq:er-mj-normalization}
	\end{equation}
	Eq.~\eqref{eq:er-mj} shows that \(n_e\) sets the total electron number density, while \(\Theta_e\) controls the high-energy tail. At higher temperatures, a larger fraction of the electrons have high \(\gamma\), shifting their characteristic synchrotron emission to higher frequencies.
	
	\subsection{Single-electron synchrotron emission}
	
	In the local magnetic field \(\boldsymbol B\), the nonrelativistic electron cyclotron frequency is~\cite{Pandya2016}
	\begin{equation}
		\nu_{\rm B}=\frac{eB}{2\pi m_ec}.
		\label{eq:er-cyclotron}
	\end{equation}
	For a relativistic electron whose velocity makes a pitch angle \(\xi\) with the magnetic field, the characteristic synchrotron frequency is
	\begin{equation}
		\nu_s(\gamma,\xi)
		=\frac{3}{2}\gamma^2\nu_{\rm B}\sin\xi
		=\frac{3eB\sin\xi}{4\pi m_ec}\gamma^2.
		\label{eq:er-single-critical}
	\end{equation}
	Defining \(y=\nu/\nu_s\), we write the spectral power of a single electron as
	\begin{equation}
		P_\nu(\gamma,\xi)
		=\frac{\sqrt{3}e^3B\sin\xi}{m_ec^2}
		F(y),
		\label{eq:er-single-power}
	\end{equation}
	where
	\begin{equation}
		F(y)=y\int_y^\infty K_{5/3}(\eta)\,d\eta.
		\label{eq:er-synchrotron-function}
	\end{equation}
	Here \(K_{5/3}\) is a modified Bessel function of the second kind. In Eq.~\eqref{eq:er-single-power}, the magnetic field strength and pitch angle set the normalization, and the characteristic frequency scales as \(\gamma^2\).
	
	\subsection{Anisotropic emission}
	
	Let \(\vartheta_B\) be the angle between the photon propagation direction and the magnetic field in the fluid frame. For electrons with \(\gamma\gg1\), emission near the critical frequency is beamed into a narrow cone of angular width \(\sim 1/\gamma\) around the velocity vector. Emission received along a given direction therefore comes predominantly from electrons with \(\xi\approx\vartheta_B\). In this beaming approximation, weighting the single-electron spectrum by \(N(\gamma)/(4\pi)\), the electron number density per unit Lorentz factor and per unit solid angle in velocity space, gives the directional emissivity~\cite{Dexter2016}
	\begin{equation}
		j_\nu^{\rm aniso}(\vartheta_B)
		= \frac{1}{4\pi}\int_1^\infty
		N(\gamma)\,P_\nu(\gamma,\vartheta_B)\,\mathrm d\gamma .
		\label{eq:er-anisotropic-integral}
	\end{equation}
	The factor \(1/(4\pi)\) comes from the isotropic distribution of electron velocity directions. The dependence on \(\vartheta_B\) allows the emissivity to vary with photon direction even for an isotropic electron momentum distribution.
	
	We define a thermal synchrotron frequency scale \(\nu_0\) and two dimensionless frequencies,
	\begin{equation}
		\nu_0=\frac{3}{2}\nu_{\rm B}\Theta_e^2,\qquad
		x_0=\frac{\nu}{\nu_0},\qquad
		x_B=\frac{x_0}{\sin\vartheta_B}.
		\label{eq:er-thermal-frequency}
	\end{equation}
	In the ultrarelativistic limit, $\beta \approx 1$ and $\Theta_e \gg 1$, so that $K_2({\Theta_e}^{-1}) \approx 2\Theta_e^2$. With $z=\gamma/\Theta_e$, the distribution becomes \(N(\gamma)\,\mathrm d\gamma=(n_e/2)z^2e^{-z}\,\mathrm dz\), and the lower integration limit \(1/\Theta_e\) can be extended to zero. Since \(\nu/\nu_s=x_B/z^2\), Eq.~\eqref{eq:er-anisotropic-integral} becomes
	\begin{align}
		j_\nu^{\rm aniso}(\vartheta_B)
		&= \frac{\sqrt{3}\,n_e e^3B\sin\vartheta_B}{8\pi m_ec^2}
		\int_0^\infty z^2e^{-z}F(x_B/z^2)\,\mathrm dz
		=\frac{n_e e^2\nu}{2\sqrt{3}\,c\Theta_e^2}\,\mathcal F(x_B),
		\label{eq:er-thermal-integral}\\
		\mathcal F(x)&\equiv
		\frac{1}{x}\int_0^\infty z^2e^{-z}F(x/z^2)\,\mathrm dz .
		\label{eq:er-directional-kernel}
	\end{align}
	Expressing \(B\sin\vartheta_B\) in terms of \(x_B\) using Eq.~\eqref{eq:er-thermal-frequency} yields the prefactor on the far right of Eq.~\eqref{eq:er-thermal-integral}. The kernel $\mathcal F(x)$ has no elementary closed form. We use the fit to \(\mathcal F\) given by Mahadevan et al.~\cite{Mahadevan:1996cc}, which gives the anisotropic emissivity used in our imaging calculations,
	\begin{equation}
		j_\nu^{\rm aniso}(\vartheta_B)=
		\frac{n_e e^2\nu}{2\sqrt{3}\,c\Theta_e^2}\,
		2.5651\left(1+\frac{1.92}{x_B^{1/3}}+\frac{0.9977}{x_B^{2/3}}\right)
		\exp\!\left[-1.8899\,x_B^{1/3}\right] .
		\label{eq:er-anisotropic-fitting}
	\end{equation}
	At fixed \(\nu>0\), \(x_B\to\infty\) as the ray approaches a direction parallel or antiparallel to the field, and the emissivity in this continuum model tends to zero. For propagation perpendicular to the field, \(x_B=x_0\) and the thermal characteristic frequency is maximal.
	
	We obtain \(\vartheta_B\) for each ray by local projection. Let \(k^\mu\) be the future-directed null tangent to the photon trajectory and \(b^\mu\) the comoving magnetic four-vector, orthogonal to \(u^\mu\). In geometrized units with \(c=1\), define \(\epsilon=-u_\mu k^\mu>0\). The unit spatial vector along the ray in the fluid frame is then \(n^\mu=k^\mu/\epsilon-u^\mu\), giving~\cite{Dexter2016}
	\begin{equation}
		\cos\vartheta_B
		=\frac{n_\mu b^\mu}{\sqrt{b_\alpha b^\alpha}}
		=\frac{k_\mu b^\mu}{(-u_\mu k^\mu)\sqrt{b_\alpha b^\alpha}} .
		\label{eq:er-covariant-pitch-angle}
	\end{equation}
	We adopt a toroidal magnetic field with \(b^\mu\propto(-u_\phi/u_t,0,0,1)\)~\cite{WangWangZeng2026}. For radial infall in a static, spherically symmetric spacetime, \(u_\phi=0\), and the field points along the local azimuthal direction. Equation~\eqref{eq:er-covariant-pitch-angle} requires only the field direction. The field strength \(B\) in Eq.~\eqref{eq:er-thermal-frequency} is specified in Section~\ref{sec3}. Along a curved ray, the local angle \(\vartheta_B\) can vary even at fixed observer inclination.
	
	\subsection{Isotropic emission}
	
	We obtain the isotropic emissivity by averaging the directional emissivity over solid angle at fixed \(n_e,\Theta_e,B,\nu\). This average also describes the mean emission from a field of given local strength whose orientations are uniformly distributed on unresolved scales. Integration over the azimuth about the field gives \(2\pi\), yielding
	\begin{align}
		j_\nu^{\rm iso}
		&\equiv\frac{1}{4\pi}\int j_\nu^{\rm aniso}(\vartheta_B)\,\mathrm d\Omega
		=\frac12\int_0^\pi j_\nu^{\rm aniso}(\vartheta_B)\sin\vartheta_B\,\mathrm d\vartheta_B
		=\frac{n_e e^2\nu}{2\sqrt{3}\,c\Theta_e^2}\,\mathcal M(x_0),
		\label{eq:er-isotropic-average}\\
		\mathcal M(x_0)
		&\equiv\frac12\int_0^\pi
		\mathcal F\!\left(\frac{x_0}{\sin\vartheta_B}\right)
		\sin\vartheta_B\,\mathrm d\vartheta_B .
		\label{eq:er-averaged-kernel}
	\end{align}
	The angular average applies to the full spectral function. Using the fit of Mahadevan et al.~\cite{Mahadevan:1996cc} to the angle-averaged kernel \(\mathcal M\), we obtain the isotropic emissivity
	\begin{equation}
		j_\nu^{\rm iso}=
		\frac{n_e e^2\nu}{2\sqrt{3}\,c\Theta_e^2}\,
		\frac{4.0505}{x_0^{1/6}}
		\left(1+\frac{0.40}{x_0^{1/4}}+\frac{0.5316}{x_0^{1/2}}\right)
		\exp\!\left[-1.8899\,x_0^{1/3}\right].
		\label{eq:er-code-isotropic}
	\end{equation}
	By Eq.~\eqref{eq:er-isotropic-average}, the isotropic and anisotropic models have the same spectral power per unit volume integrated over all directions at fixed local conditions, \(4\pi j_\nu^{\rm iso}=\int j_\nu^{\rm aniso}\,\mathrm d\Omega\). The power emitted along a particular ray can nevertheless differ. Equations~\eqref{eq:er-anisotropic-fitting} and~\eqref{eq:er-code-isotropic} approximate the respective integrals for the synchrotron continuum of a relativistic thermal electron population. Applying these expressions in the outer flow, where \(\Theta_e\) drops to order unity or below, extrapolates the high-temperature approximation~\cite{Mahadevan:1996cc}.
	
	\subsection{Radiative transfer}
	
	In a local comoving inertial frame, the proper path length \(\mathrm d\ell_{\rm prop}>0\) increases along the photon propagation direction. Neglecting scattering and polarization coupling, we write the radiative transfer equation as~\cite{RybickiLightman1979}
	\begin{equation}
		\frac{\mathrm d I_\nu}{\mathrm d\ell_{\rm prop}}
		=j_\nu-\alpha_\nu I_\nu .
		\label{eq:er-transfer-local}
	\end{equation}
	Here $I_\nu$ is the specific intensity, $j_\nu$ the emissivity, and \(\alpha_\nu\) the absorption coefficient. For thermal electrons, Kirchhoff's law gives
	\begin{equation}
		\alpha_\nu=\frac{j_\nu}{B_\nu(T_e)},\qquad
		B_\nu(T_e)=\frac{2h\nu^3}{c^2}
		\frac{1}{\exp[h\nu/(k_{\rm B}T_e)]-1}.
		\label{eq:er-kirchhoff}
	\end{equation}
	Where \(h\nu\ll k_{\rm B}T_e\) in the emitting plasma, the numerical calculation can use the Rayleigh--Jeans approximation~\cite{RybickiLightman1979},
	\begin{equation}
		B_\nu(T_e)=\frac{2k_{\rm B}T_e\nu^2}{c^2},\qquad
		\alpha_\nu=\frac{c^2 j_\nu}{2k_{\rm B}T_e\nu^2}.
		\label{eq:er-rayleigh-jeans}
	\end{equation}
	Thus, in an ordered magnetic field, directional emission and self-absorption have the same angular dependence.
	
	Along a null geodesic, the frequency measured in the fluid frame varies with position. For an observer \(O\) with four-velocity \(u_{\rm obs}^\mu\), the frequency-shift factor at the emission point \(P\) is
	\begin{equation}
		g(P)=\frac{\nu_{\rm obs}}{\nu(P)}
		=\frac{[-u_{\rm obs}\cdot k]_O}{[-u\cdot k]_P}.
		\label{eq:er-redshift}
	\end{equation}
	For collisionless propagation, Liouville's theorem implies that \(I_\nu/\nu^3\) is conserved along a ray in vacuum. Choose an affine parameter \(\lambda\) increasing toward the future and normalize \(k^\mu=\mathrm dx^\mu/\mathrm d\lambda\) so that \(-u\cdot k=\nu\). The proper path length then satisfies \(\mathrm d\ell_{\rm prop}=-u_\mu\mathrm dx^\mu=\nu\,\mathrm d\lambda\). Equation~\eqref{eq:er-transfer-local} gives the covariant transfer equation~\cite{YounsiWuFuerst2012}
	\begin{equation}
		\label{eq:er-covariant-transfer}
		\frac{\mathrm d\mathcal I}{\mathrm d\lambda}
		=\mathcal J-\mathcal A\,\mathcal I,\qquad
		\mathcal I=\frac{I_\nu}{\nu^3},\qquad
		\mathcal J=\frac{j_\nu}{\nu^2},\qquad
		\mathcal A=\nu\alpha_\nu .
	\end{equation}
	All three combinations are Lorentz invariant. As a ratio of frequencies, the frequency-shift factor is independent of the constant normalization of the affine parameter.
	
	The foreground optical depth from the emission point \(P\) to the observer \(O\) is
	\begin{equation}
		\tau(P,O)=\int_P^O \alpha_{\nu_{\rm obs}/g(Q)}(Q)\,\mathrm d\ell_{\rm prop}(Q).
		\label{eq:er-optical-depth}
	\end{equation}
	Let \(I^{\rm b}_{\nu}\) be the incident specific intensity at the boundary point \(P_b\), and let \(g_{\rm b}=g(P_{\rm b})\). Applying an integrating factor to Eq.~\eqref{eq:er-covariant-transfer} gives the observed specific intensity,
	\begin{equation}
		I_{\nu}^{\rm obs}
		=g_{\rm b}^3 I^{\rm b}_{\nu}\,
		e^{-\tau(P_{\rm b},O)}
		+\int_{P_{\rm b}}^O
		g(P)^3\,j_{\nu}(P)\,
		e^{-\tau(P,O)}\,\mathrm d\ell_{\rm prop}(P).
		\label{eq:er-formal-transfer}
	\end{equation}
	For an optically thin emitting path with zero incident boundary intensity, Eq.~\eqref{eq:er-formal-transfer} reduces to \(I_{\nu}^{\rm obs}=\int g^3 j_{\nu}\,\mathrm d\ell_{\rm prop}\).
	
	\section{Shadow images of neutron stars and black holes}
	\label{sec5}
	
	We combine the interior and exterior metrics, the radiatively inefficient accretion flow (RIAF), and the electron emission model described above to compute neutron star intensity maps for isotropic and anisotropic emission. We compare these maps with those of a Schwarzschild black hole. All images are calculated at an observing frequency of \(230\,\mathrm{GHz}\) for a radially infalling flow, using the neutron star parameters of Section~2. The observed specific intensity accumulates along each ray according to the relativistic radiative transfer equation~\cite{narayan2021polarized,WangWangZeng2026}.
	
	\subsection{Null geodesics and the photon sphere}
	
	We first consider photon propagation in the exterior of the neutron star and around a Schwarzschild black hole. The null geodesics of the spacetime in Eq.~\eqref{eq:schwarzschild-exterior} obey~\cite{CieslikMach2023}
	\begin{align}
		\label{u/mu}
		u^{t} &=\frac{rE}{r-2M}, \nonumber\\
		u^{r} &=\pm\sqrt{E^{2}-{\frac{r-2M}{r^3}}L^2},\nonumber\\
		u^{\theta}&=\pm \frac{1}{r^2} \sqrt{L^2 - \frac{{L_z}^2}{\sin^2 \theta}}, \nonumber\\
		u^{\phi} &= \frac{L_z}{r^2 \sin^2 \theta}.
	\end{align}
	Here $E$, $L$, and $L_z$ are the conserved energy, total angular momentum, and axial component of angular momentum associated with the Killing symmetries.
	In the equatorial plane $\left(\theta = \dfrac{\pi}{2}\right)$, the radial equation can be written as $\left(\frac{d r}{d\lambda}\right)^{2}+V_{\mathrm{eff}}(r)=E^{2}$, with effective potential
	\begin{align}
		V_{\mathrm{eff}}(r)=\frac{L^{2}}{r^{2}}\left(1-\frac{2M}{r}\right).
	\end{align}
	We define the impact parameter as
	\begin{equation}
		b\equiv\frac{L}{E},
	\end{equation}
	A photon on a circular orbit of radius $r=r_{\mathrm{ph}}$ has vanishing radial velocity and acceleration,
	\begin{equation}
		\frac{d r}{d\lambda}=0,
		\qquad
		\frac{d^{2}r}{d\lambda^{2}}=0.
	\end{equation}
	so the radial equation requires
	\begin{equation}
		V_{\mathrm{eff}}(r_{\mathrm{ph}})=E^{2},
		\qquad
		\left.\frac{d V_{\mathrm{eff}}}{d r}\right|_{r_{\mathrm{ph}}}=0.
		\label{eq:circ-cond}
	\end{equation}
	or, explicitly,
	\begin{equation}
		\frac{r_{\mathrm{ph}}-2M}{r_{\mathrm{ph}}^3}b^2=1,
		\qquad
		-\frac{2}{r_{\mathrm{ph}}^3}+\frac{6M}{r_{\mathrm{ph}}^4}=0.
		\label{V1}
	\end{equation}
	
	A photon on a stable orbit can remain bound over long times. Near an unstable orbit, a photon may circle the black hole before departing from the orbit. Instability requires~\cite{PerlickTsupko2022}
	\begin{align}
		\label{V2}
		\left.\dfrac{\partial^{2}V_{\text{eff}}(r)}{\partial r^{2}}\right|_{r=r_{ph}} < 0.
	\end{align}
	Equations~\eqref{V1} and~\eqref{V2} give the radius and critical impact parameter of the unstable photon orbit,
	\begin{align}
		r_{\mathrm{ph}} &=3M, \\
		b_{c} &= 3\sqrt{3}M.
	\end{align}
	The Schwarzschild photon sphere thus has a unique radius, $1.5$ times the event horizon radius. For photons incident from infinity, $b_{c}$ separates capture from escape.
	Equation~\eqref{eq:mass-radius} gives
	\begin{equation}
		R=\frac{4}{1+k}M
	\end{equation}
	For $k<0$, we have $R>4M>r_{\mathrm{ph}}$. The Schwarzschild photon-sphere radius then lies below the stellar surface. The absorbing surface precludes the higher-order images associated with this orbit, as illustrated by the photon trajectories in Section~6.
	
	\subsection{Image intensity and the scale of the neutron star brightness edge}
	
	We use the same nonlinear intensity mapping for all images and intensity profiles. Let $q=I_{\nu}^{\rm obs}/I_{\max}$, where $I_{\max}$ is the maximum specific intensity in each image. The color bars and the vertical axes of the profiles show the transformed intensity
	\begin{equation}
		\mathcal D(q)=
		\begin{cases}
			\displaystyle\frac{1}{\log_2(1+q^{-1})},&q>0,\\[4pt]
			0,&q=0.
		\end{cases}
		\label{eq:s6-display}
	\end{equation}
	The function increases monotonically with $q$ and satisfies $\mathcal D(1)=1$. It preserves the ordering of intensities and the locations of extrema within each image while making faint emission more visible.
	
	Consider a null geodesic in the Schwarzschild exterior whose radial turning point lies on the stellar surface, \(r=R\).
	Setting the radial velocity in Eq.~\eqref{u/mu} to zero gives the impact parameter of a ray grazing the surface,
	\begin{equation}
		b_R=\frac{R}{\sqrt{1-2M/R}}
		=R\sqrt{\frac{2}{1-k}} .
		\label{eq:s6-grazing-impact}
	\end{equation}
	The second equality follows from Eq.~\eqref{eq:mass-radius}. For the values \(k=-0.44\), \(-0.34\), and \(-0.25\) adopted in Eq.~\eqref{eq:adopted-parameters}, Eq.~\eqref{eq:mass-radius} gives compactnesses \(M/R\) of \(0.140\), \(0.165\), and \(0.1875\), respectively. The corresponding grazing impact parameters \(b_R\) are \(14.85\), \(15.39\), and \(15.94\). In Figs.~\ref{indensity x tong} and~\ref{indensity x yi}, the peaks in the horizontal profiles move outward from the red to the green to the blue curves. They lie at \(|x|\) of approximately \(15\) to \(16\), consistent with the grazing impact parameters. Rays inside the apparent stellar limb collect emission only from the near side of the flow. Rays that just clear the surface and turn back toward large radii also sample gas beyond the turning point. This change in the emitting path produces a steep brightness gradient near \(b_R\).
	
	\subsection{Neutron star images and intensity profiles for isotropic emission}
	
	\begin{figure}[!htbp]
		\centering 
		
		\subfigure[$k=-0.44,\theta=0.001^\circ$]{\includegraphics[scale=0.4]{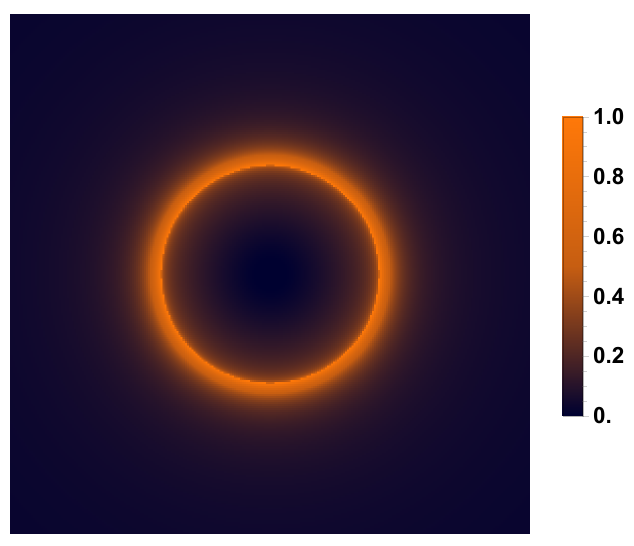}}
		\subfigure[$k=-0.34,\theta=0.001^\circ$]{\includegraphics[scale=0.4]{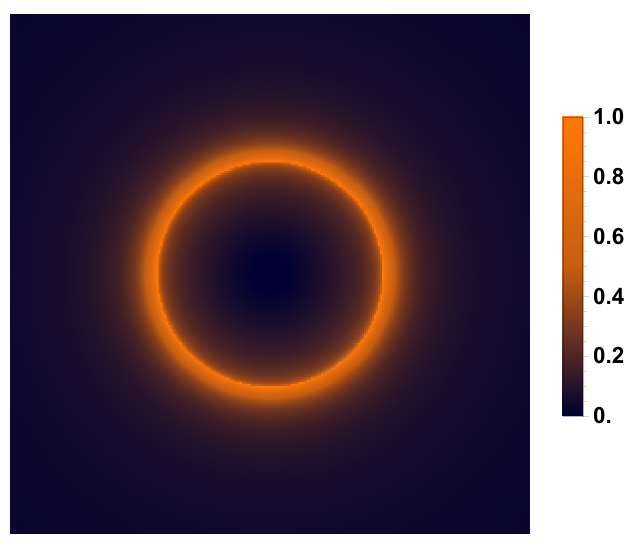}}
		\subfigure[$k=-0.25,\theta=0.001^\circ$]{\includegraphics[scale=0.4]{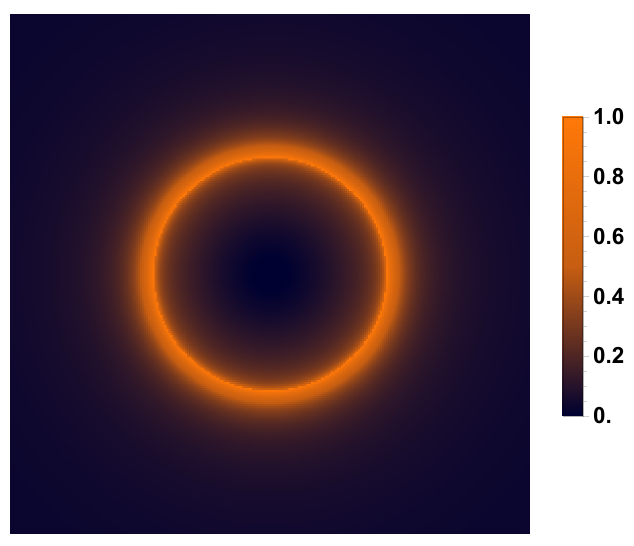}}
		
		\subfigure[$k=-0.44,\theta=17^\circ$]
		{\includegraphics[scale=0.4]{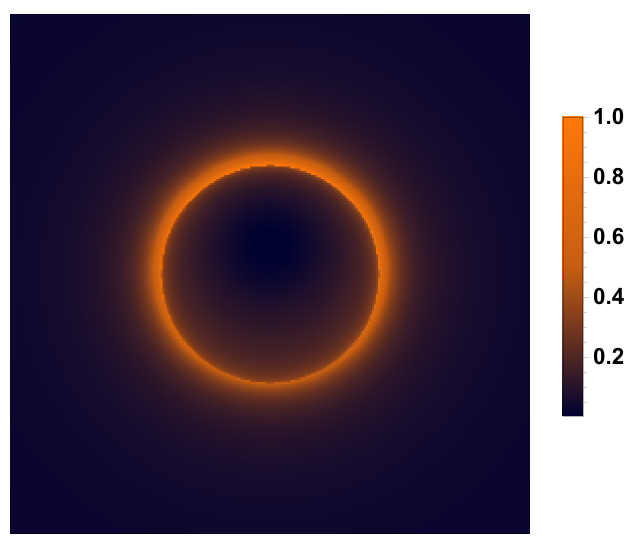}}
		\subfigure[$k=-0.34,\theta=17^\circ$]{\includegraphics[scale=0.4]{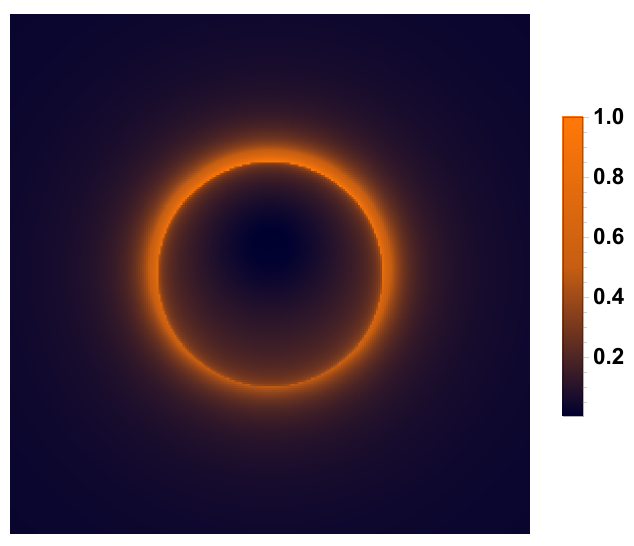}}
		\subfigure[$k=-0.25,\theta=17^\circ$]{\includegraphics[scale=0.4]{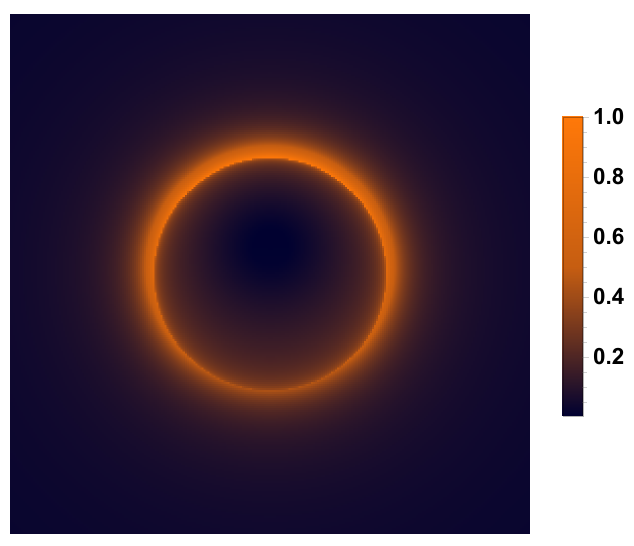}}
		
		\subfigure[$k=-0.44,\theta=60^\circ$]{\includegraphics[scale=0.4]{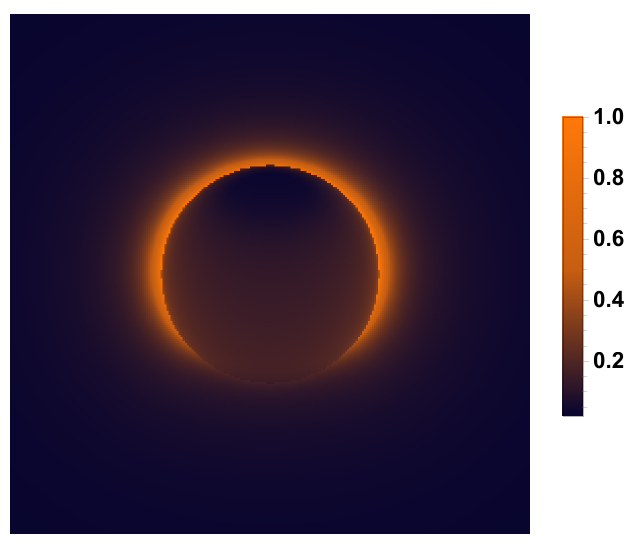}}
		\subfigure[$k=-0.34,\theta=60^\circ$]{\includegraphics[scale=0.4]{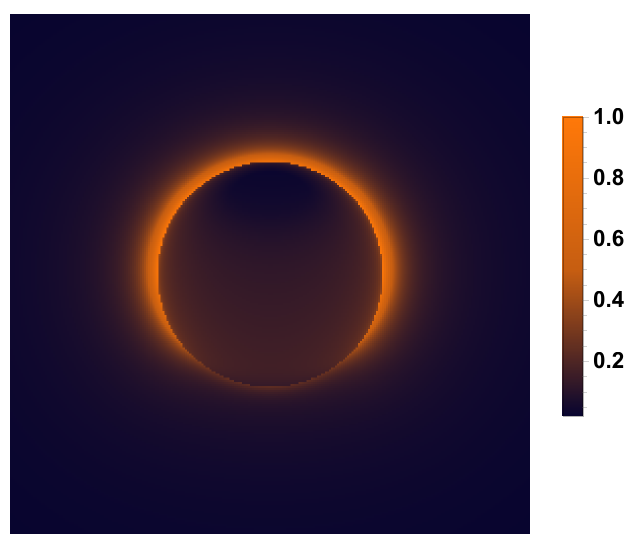}}
		\subfigure[$k=-0.25,\theta=60^\circ$]{\includegraphics[scale=0.4]{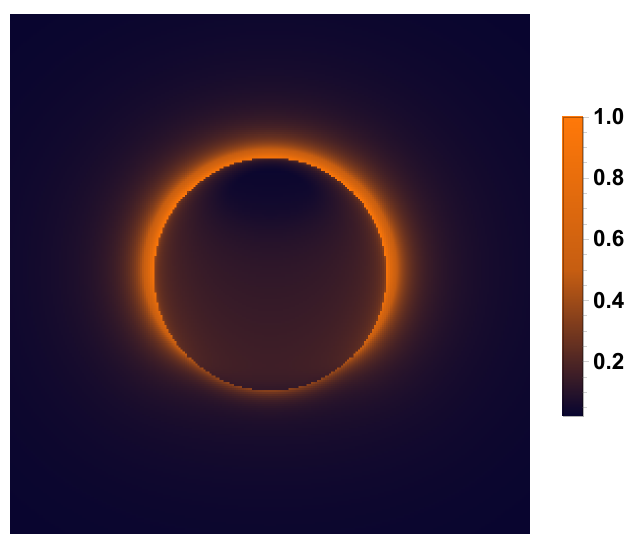}}
		
		\subfigure[$k=-0.44,\theta=85^\circ$]{\includegraphics[scale=0.4]{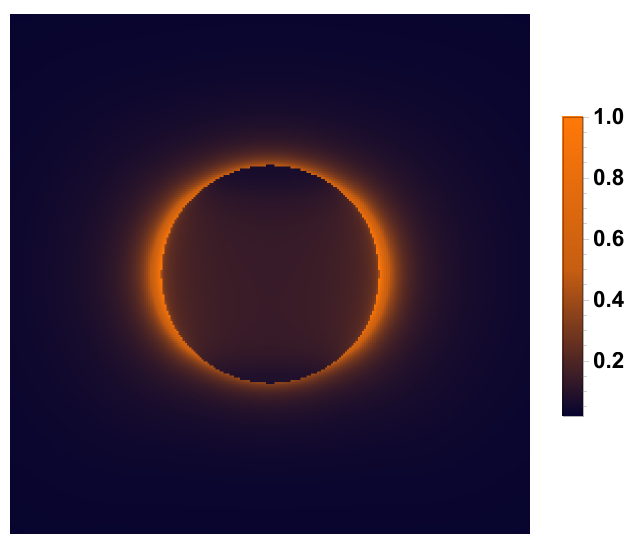}}
		\subfigure[$k=-0.34,\theta=85^\circ$]{\includegraphics[scale=0.4]{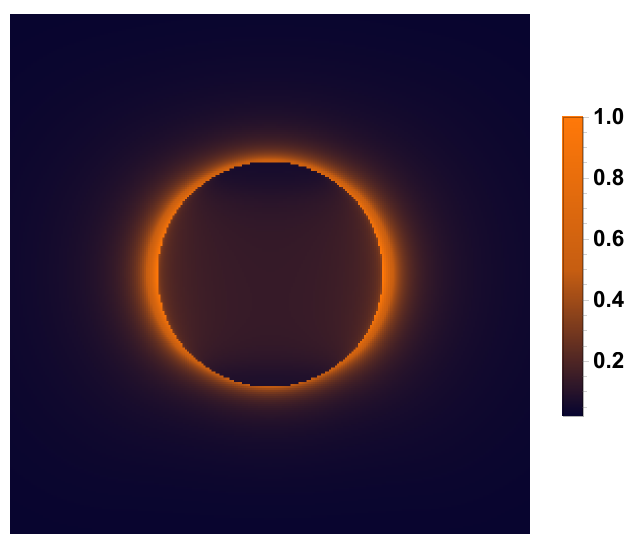}}
		\subfigure[$k=-0.25,\theta=85^\circ$]{\includegraphics[scale=0.4]{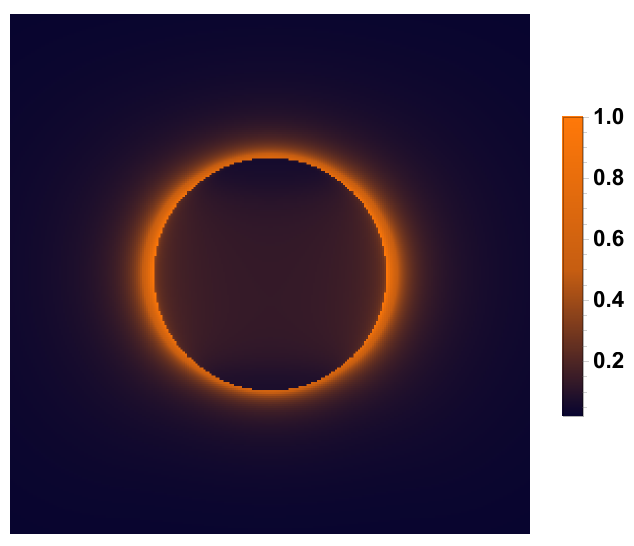}}
		
		\caption{Neutron star shadow images at 230~GHz for a radially infalling RIAF with isotropic emission. The stellar parameters are fixed at $R=12.6$ and $p_0=0.09$.}
		\label{star tong}
	\end{figure}
	
	Figure~\ref{star tong} shows neutron star images for isotropic emission. The viewing inclination increases down the rows, and $k$ increases across the columns. In the nearly face-on view, a bright, nearly circular rim surrounds a central brightness depression, and emission outside the rim fades with increasing screen radius. The rim lies near the apparent stellar limb. Rays that graze the surface traverse the dense, hot flow near its inner boundary and accumulate emission over a long effective path. Rays traced back inside the limb terminate at the stellar surface and collect radiation only from the near side of the flow. At low inclination, the central lines of sight also pass predominantly through the low-density polar region, further reducing the central brightness.
	
	At fixed inclination, the ring expands with increasing $k$, as predicted by Eq.~\eqref{eq:s6-grazing-impact}. The circular occultation boundary remains distinct at all inclinations, while the brightness around the ring varies with viewing angle. At $\theta=17^\circ$, the upper arc is visibly brighter than the lower arc. At $60^\circ$, the upper half and both sides are bright, the lower arc is fainter, and faint emission fills a broad region below the image center. At $85^\circ$, the left and right sides are most prominent, the center retains finite intensity, and the brightness distribution approaches reflection symmetry about the horizontal axis. Central emission changes the shape of the brightness depression, while the apparent stellar limb remains nearly circular.
	
	\begin{figure}[!htbp]
		\centering 
		
		\subfigure[$\theta=0.001^\circ$]{\includegraphics[scale=0.85]{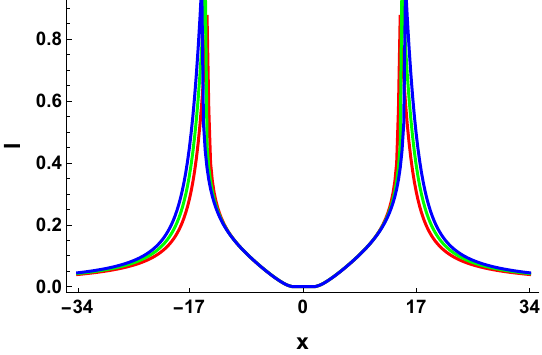}}
		\subfigure[$\theta=17^\circ$]{\includegraphics[scale=0.85]{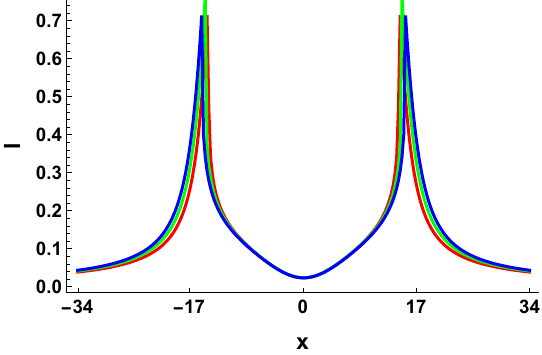}}
		\subfigure[$\theta=60^\circ$]{\includegraphics[scale=0.85]{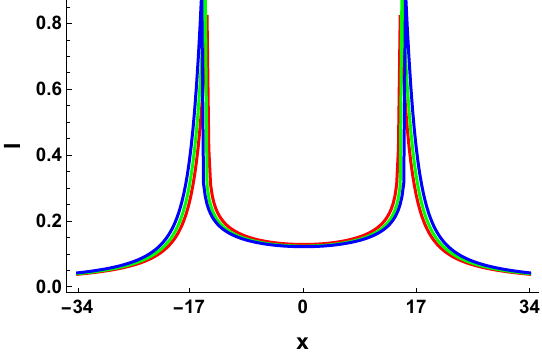}}
		\subfigure[$\theta=85^\circ$]{\includegraphics[scale=0.85]{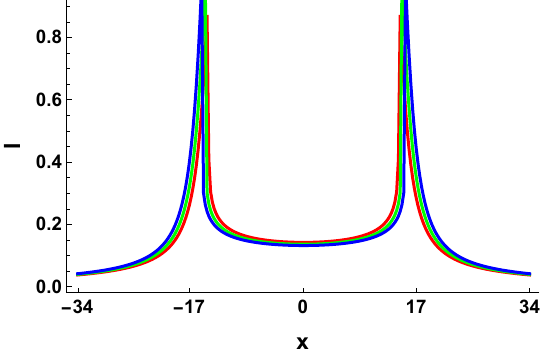}}
		
		\caption{Horizontal ($x$) intensity profiles at 230~GHz for the radially infalling flow with isotropic emission. Red, green, and blue denote $k=-0.44$, $k=-0.34$, and $k=-0.25$, respectively.}
		\label{indensity x tong}
	\end{figure}
	
	\begin{figure}[!htbp]
		\centering 
		\subfigure[$\theta=0.001^\circ$]{\includegraphics[scale=0.85]{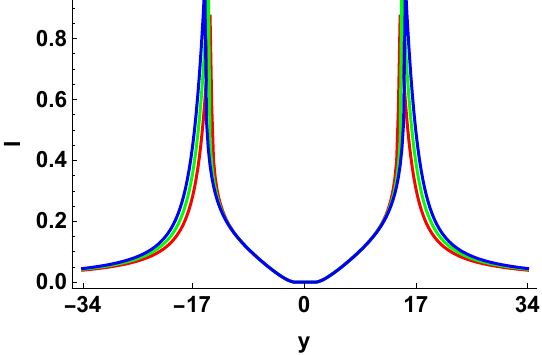}}
		\subfigure[$\theta=17^\circ$]{\includegraphics[scale=0.85]{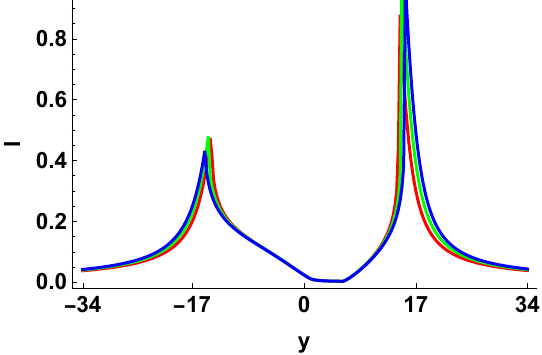}}
		\subfigure[$\theta=60^\circ$]{\includegraphics[scale=0.85]{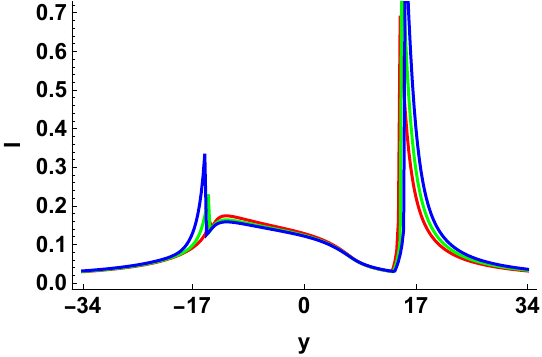}}
		\subfigure[$\theta=85^\circ$]{\includegraphics[scale=0.85]{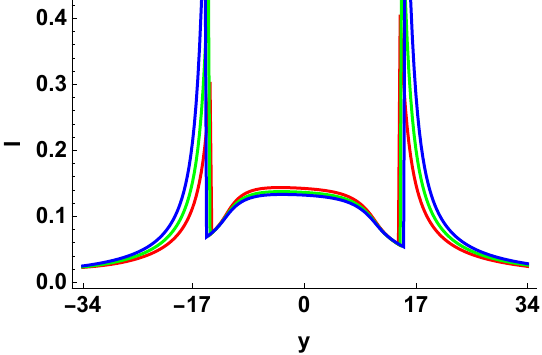}}
		
		\caption{Vertical ($y$) intensity profiles at 230~GHz for the radially infalling flow with isotropic emission. Red, green, and blue denote $k=-0.44$, $k=-0.34$, and $k=-0.25$, respectively.}
		\label{indensity y tong}
	\end{figure}
	
	Figures~\ref{indensity x tong} and~\ref{indensity y tong} show horizontal and vertical intensity profiles, respectively, along cuts passing close to the image center. The red, green, and blue curves correspond to $k=-0.44,-0.34,-0.25$, respectively. In the nearly face-on view, both profiles exhibit two approximately symmetric peaks, a central minimum close to zero, and smooth outer tails. Both peaks shift outward as $k$ increases, confirming the expansion of the rim seen in the images.
	
	The horizontal profiles retain left--right symmetry at all four inclinations. The central minimum is deep at low inclinations. At $60^\circ$ and $85^\circ$, a broad, shallow depression extends between the peaks, with a central intensity of order $0.1$ on the display scale. The vertical profiles are more sensitive to inclination. At $17^\circ$, the peak at $y>0$ is appreciably higher than its counterpart at $y<0$, and the minimum is offset from the geometric center. At $60^\circ$, a strong peak persists at positive $y$, while a weaker rim peak at negative $y$ develops a broad shoulder extending toward the center. At $85^\circ$, a relatively flat central enhancement lies between the rim peaks, separated from each by a local minimum. The minima correspond to the darker patches above and below the image center, and foreground emission partially fills the center.
	
	These symmetries are consistent with a radially infalling, axisymmetric flow that is symmetric about the equatorial plane. Axial symmetry in this flow gives approximately symmetric horizontal profiles at all inclinations. At intermediate inclinations, rays above and below the image center sample different emitting regions, projected velocities, and paths subject to occultation. The vertical profiles can therefore be asymmetric. As the line of sight approaches the equatorial plane, the equatorial reflection symmetry of the flow approximately restores symmetry in the vertical profiles.
	
	\subsection{Images and intensity profiles for anisotropic emission}
	\label{s6:aniso}
	
	\begin{figure}[!htbp]
		\centering 
		
		\subfigure[$k=-0.44,\theta=0.001^\circ$]{\includegraphics[scale=0.4]{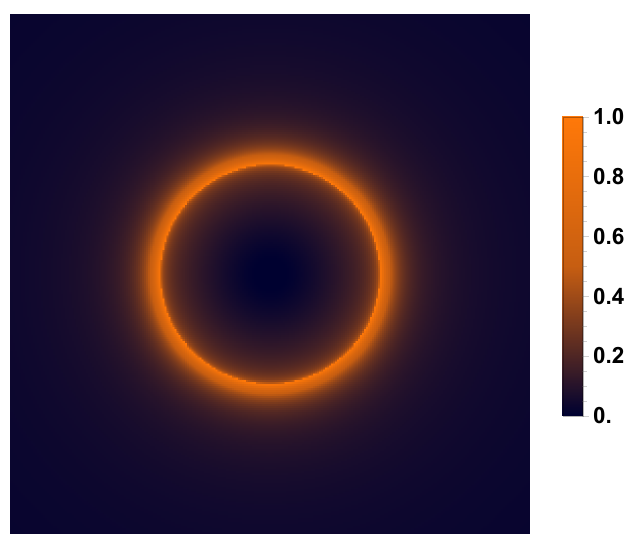}}
		\subfigure[$k=-0.34,\theta=0.001^\circ$]{\includegraphics[scale=0.4]{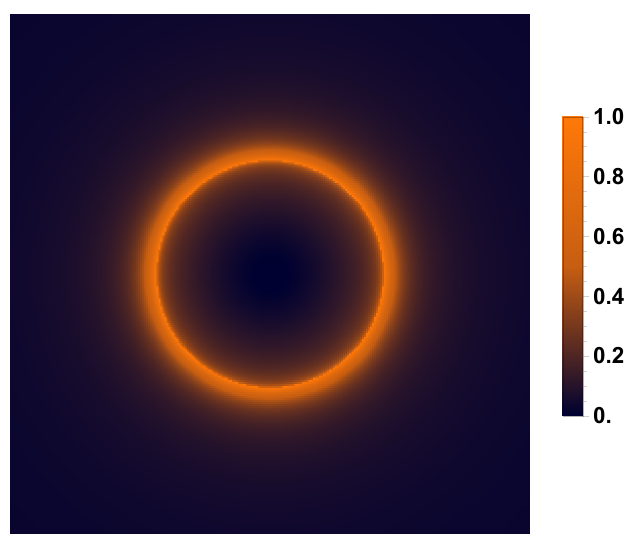}}
		\subfigure[$k=-0.25,\theta=0.001^\circ$]{\includegraphics[scale=0.4]{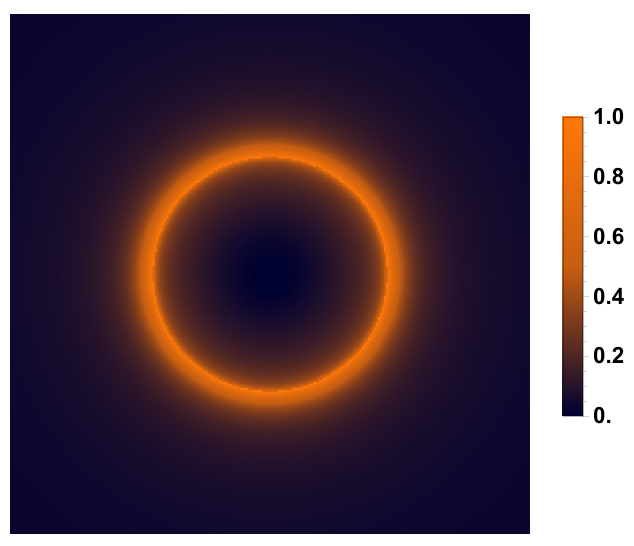}}
		
		\subfigure[$k=-0.44,\theta=17^\circ$]
		{\includegraphics[scale=0.4]{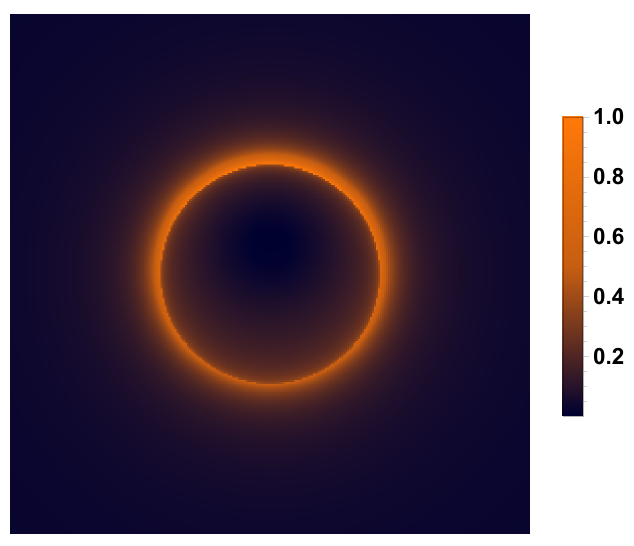}}
		\subfigure[$k=-0.34,\theta=17^\circ$]{\includegraphics[scale=0.4]{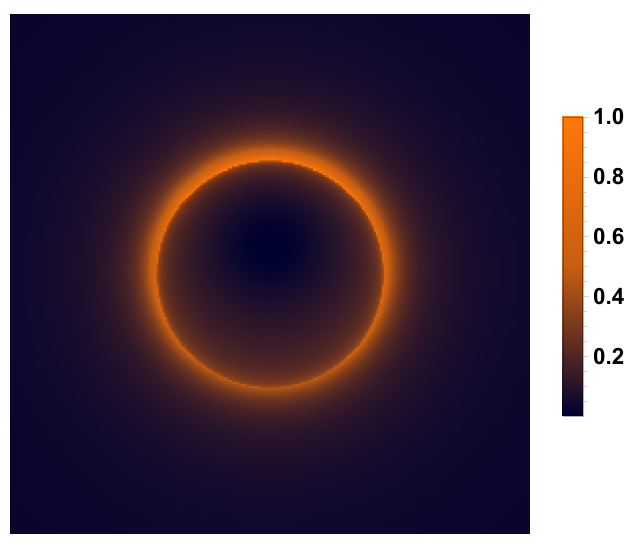}}
		\subfigure[$k=-0.25,\theta=17^\circ$]{\includegraphics[scale=0.4]{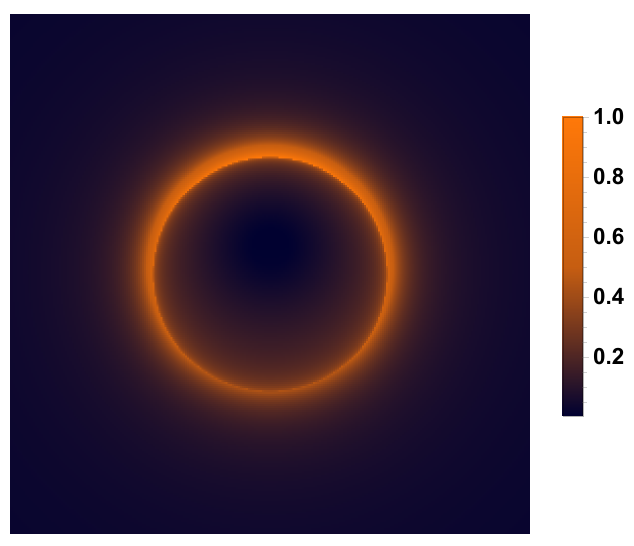}}
		
		\subfigure[$k=-0.44,\theta=60^\circ$]{\includegraphics[scale=0.4]{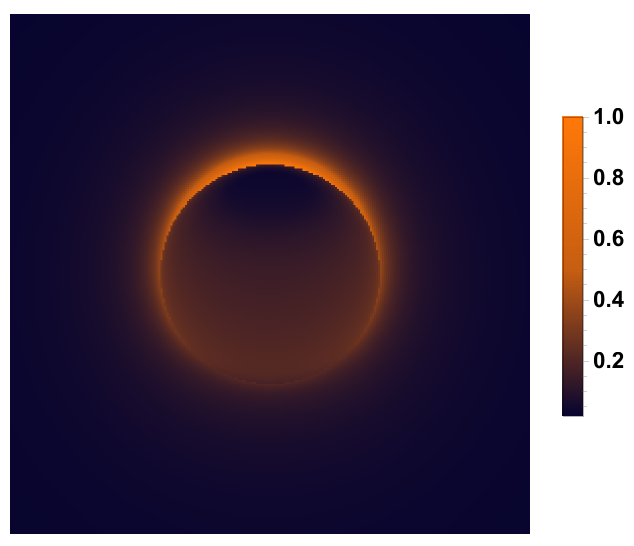}}
		\subfigure[$k=-0.34,\theta=60^\circ$]{\includegraphics[scale=0.4]{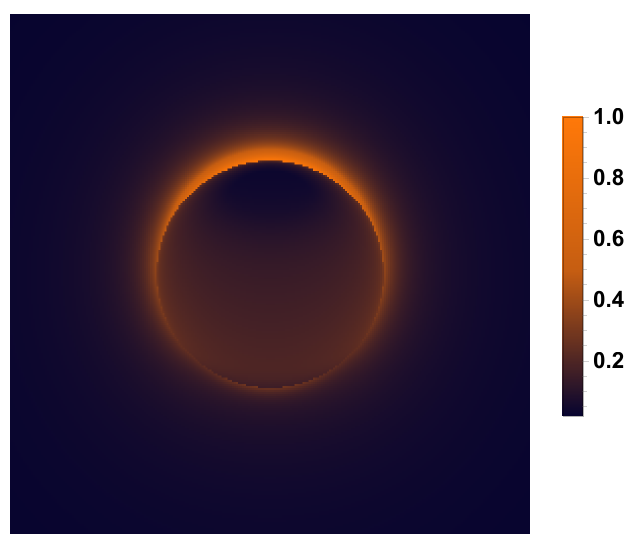}}
		\subfigure[$k=-0.25,\theta=60^\circ$]{\includegraphics[scale=0.4]{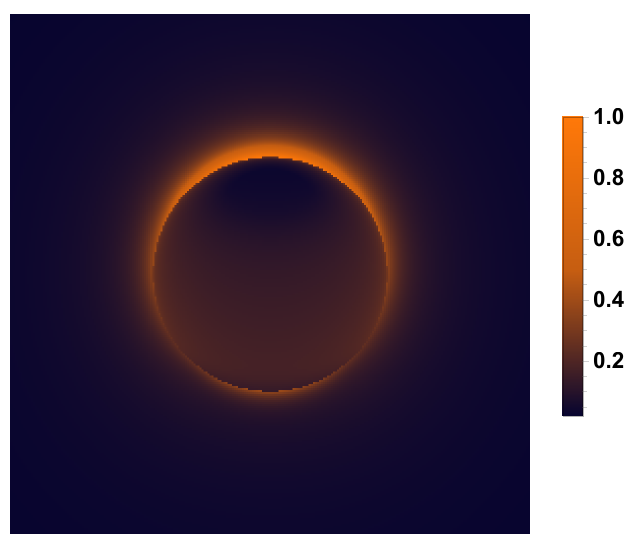}}
		
		\subfigure[$k=-0.44,\theta=85^\circ$]{\includegraphics[scale=0.4]{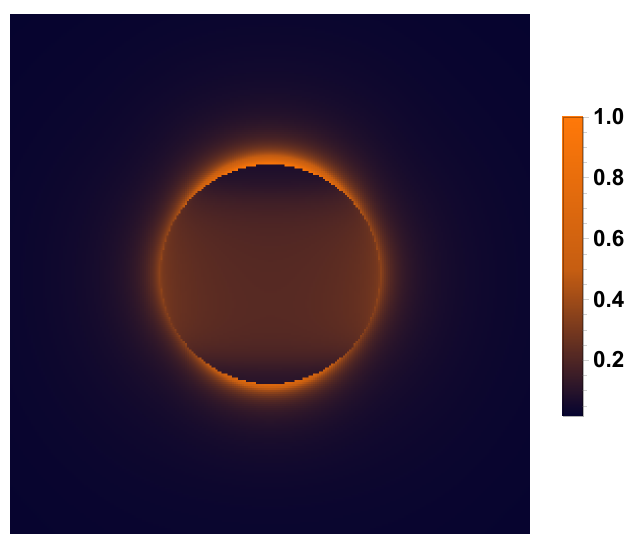}}
		\subfigure[$k=-0.34,\theta=85^\circ$]{\includegraphics[scale=0.4]{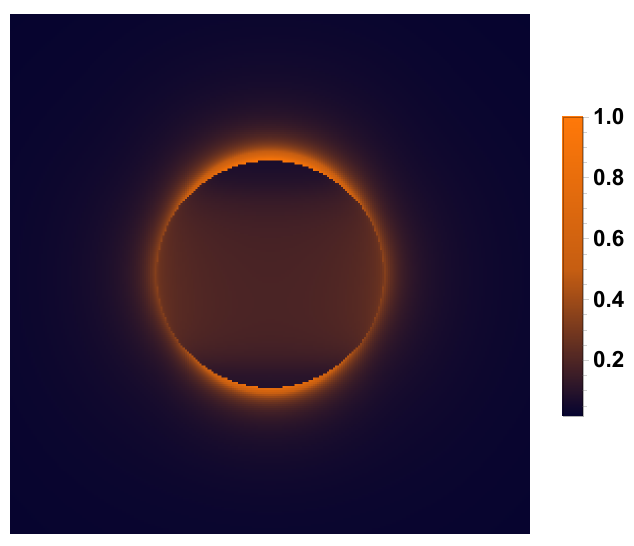}}
		\subfigure[$k=-0.25,\theta=85^\circ$]{\includegraphics[scale=0.4]{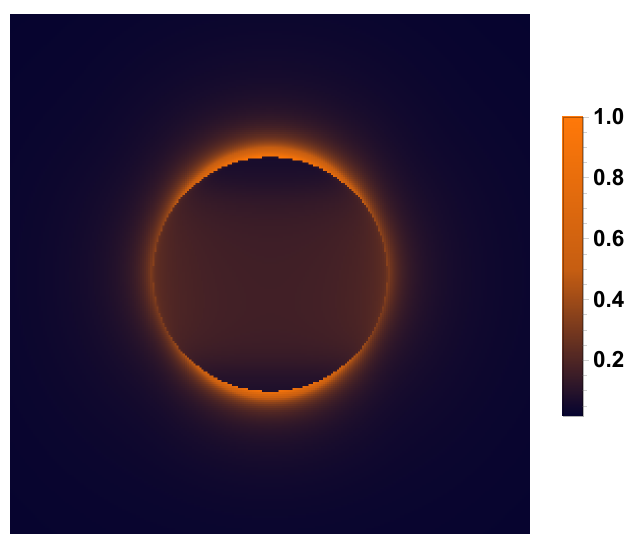}}
		\caption{Neutron star shadow images at 230~GHz for a radially infalling RIAF with anisotropic emission. The stellar parameters are fixed at $R=12.6$ and $p_0=0.09$.}
		\label{star yi}
	\end{figure}
	
\begin{figure}[!htbp]
		\centering 
		
		\subfigure[$\theta=0.001^\circ$]{\includegraphics[scale=0.85]{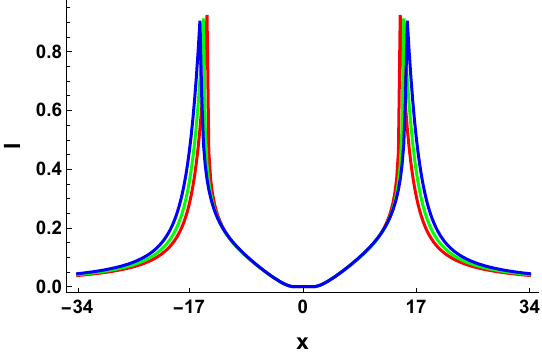}}
		\subfigure[$\theta=17^\circ$]{\includegraphics[scale=0.85]{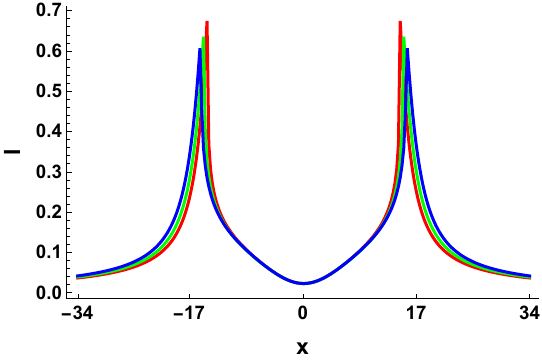}}
		\subfigure[$\theta=60^\circ$]{\includegraphics[scale=0.85]{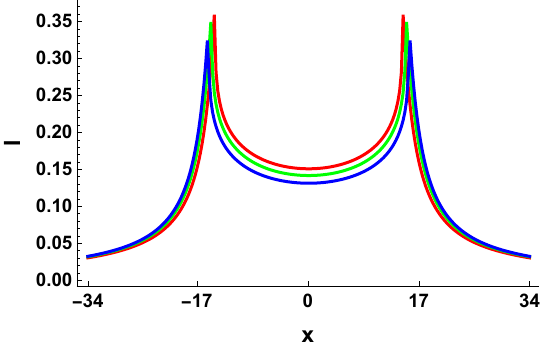}}
		\subfigure[$\theta=85^\circ$]{\includegraphics[scale=0.85]{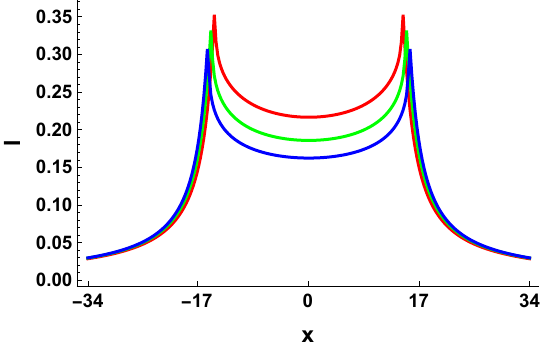}}
		\caption{Horizontal ($x$) intensity profiles at 230~GHz for the radially infalling flow with anisotropic emission. Red, green, and blue denote $k=-0.44$, $k=-0.34$, and $k=-0.25$, respectively.}
		\label{indensity x yi}
	\end{figure}

\begin{figure}[!htbp]
		\centering 
		\subfigure[$\theta=0.001^\circ$]{\includegraphics[scale=0.85]{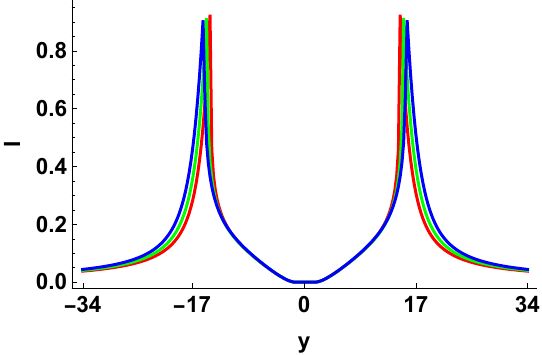}}
		\subfigure[$\theta=17^\circ$]{\includegraphics[scale=0.85]{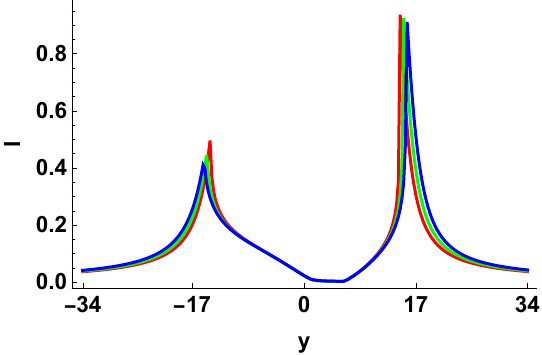}}
		\subfigure[$\theta=60^\circ$]{\includegraphics[scale=0.85]{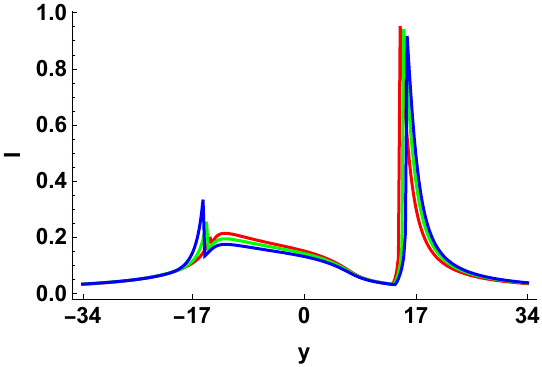}}
		\subfigure[$\theta=85^\circ$]{\includegraphics[scale=0.85]{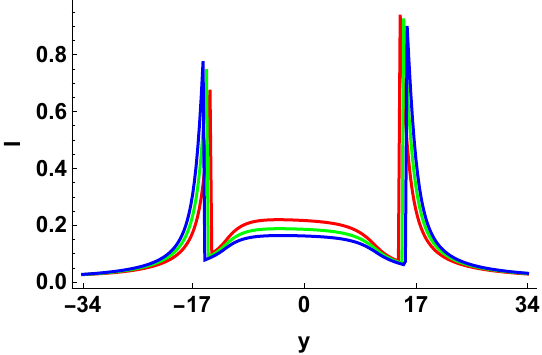}}
		
		\caption{Vertical ($y$) intensity profiles at 230~GHz for the radially infalling flow with anisotropic emission. Red, green, and blue denote $k=-0.44$, $k=-0.34$, and $k=-0.25$, respectively.}
		\label{indensity y yi}
	\end{figure}

	Figure~\ref{star yi} shows the neutron star images obtained when the angular dependence of synchrotron emission is retained. Figures~\ref{indensity x yi} and~\ref{indensity y yi} show the corresponding horizontal and vertical profiles. The emission anisotropy depends on the angle $\vartheta_B$ between the toroidal magnetic field and the photon direction in the comoving frame, through the thermal synchrotron emissivity described in Section~4~\cite{Mahadevan:1996cc,Dexter2016}. At fixed local thermodynamic conditions, $\sin\vartheta_B$ decreases as the photon direction approaches the field direction, suppressing emission at a given frequency. The brightness around the ring therefore depends on the range of angles sampled along the ray for each pixel.
	
	In the nearly face-on view, the image remains nearly circularly symmetric, and the rim lies close to its position for isotropic emission. For an observer on the axis, the ray orbital planes contain the symmetry axis. In the nearly axial view, the local photon direction is approximately perpendicular to the toroidal magnetic field, and the angular factor varies little with screen azimuth. Both profiles retain two peaks and a central minimum close to zero. At fixed geometry, the primary effect of changing the angular emission law is to redistribute brightness.
	
	Projection effects associated with the toroidal field become more pronounced as inclination increases. At $17^\circ$, the upper and lower arcs already differ in brightness, although the ring is still nearly complete. At $60^\circ$, the brightest emission is concentrated in the upper arc. The left and right sides of the rim are distinctly fainter, and faint emission extends over a broad region below the center. At $85^\circ$, the bright upper and lower arcs and fainter sides give the ring a vertically elongated appearance. This elongation is most apparent in the brightness distribution and the outer halo. The nearly circular stellar limb remains discernible.
	
	The intensity profiles quantify this azimuthal dependence. At high inclinations the peaks in the horizontal profiles are substantially lower for anisotropic emission, reaching only about $0.3$--$0.4$ on the display scale at $60^\circ$ and $85^\circ$. The vertical profiles still attain values close to the image maximum, locating the brightest emission on the upper or lower arcs. At $85^\circ$, the horizontal profile has a broad, shallow central trough with displayed intensities of about $0.16$--$0.22$. The vertical profile exhibits two bright peaks, minima just inside the rim, and a relatively flat central enhancement. Its central intensity is appreciably higher than in the nearly face-on view. For this magnetic field geometry, the directionality of the emission thus changes the contrast between the center and different parts of the rim. At each inclination the peaks move outward with increasing $k$. In the high-inclination horizontal profiles, the red curve generally lies above the green and blue curves at the center and at the two peaks. The ordering reverses in the outer tails. For anisotropic emission, $k$ therefore affects both the image size and the shape of the normalized intensity profile.
	
	\subsection{Comparison with a Schwarzschild black hole of equal mass}
	\begin{figure}[!htbp]
		\centering 
		\subfigure[NS, isotropic]{\includegraphics[scale=0.332]{theta=0du,R=12.6,k=-0.44,p0=0.09_tong_.pdf}}
		\subfigure[NS, anisotropic]{\includegraphics[scale=0.332]{theta=0du,R=12.6,k=-0.44,p0=0.09_yi_.pdf}}
		\subfigure[BH, isotropic]{\includegraphics[scale=0.332]{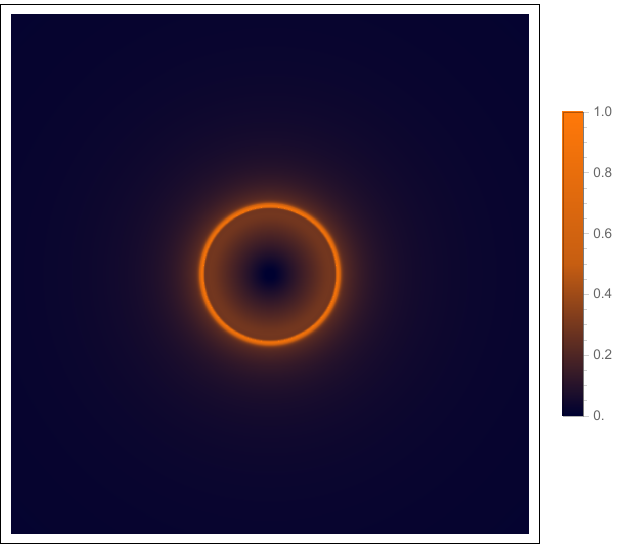}}
		\subfigure[BH, anisotropic]{\includegraphics[scale=0.332]{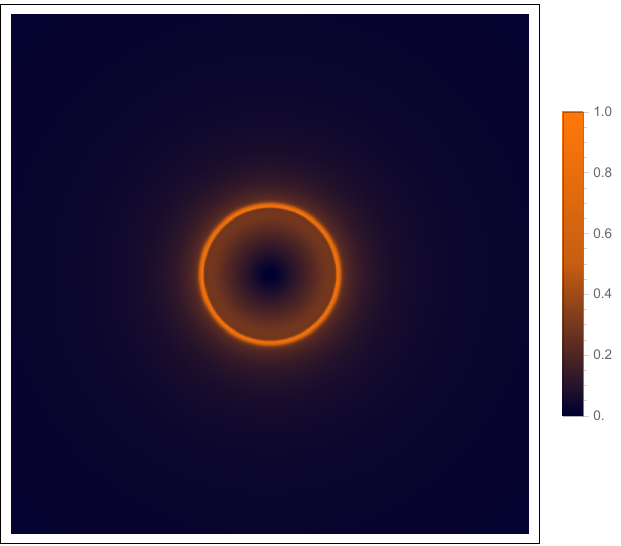}}
		
		\subfigure[NS, isotropic]{\includegraphics[scale=0.332]{theta=85du,R=12.6,k=-0.44,p0=0.09_tong_.pdf}}
		\subfigure[NS, anisotropic]{\includegraphics[scale=0.332]{theta=85du,R=12.6,k=-0.44,p0=0.09_yi_.pdf}}
		\subfigure[BH, isotropic]{\includegraphics[scale=0.332]{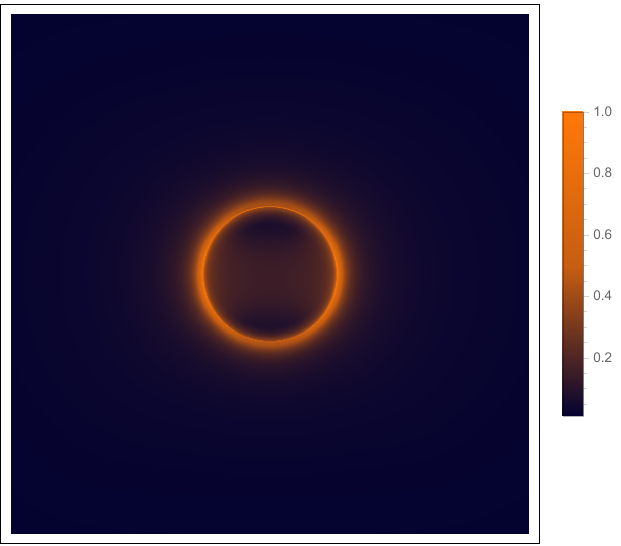}}
		\subfigure[BH, anisotropic]{\includegraphics[scale=0.332]{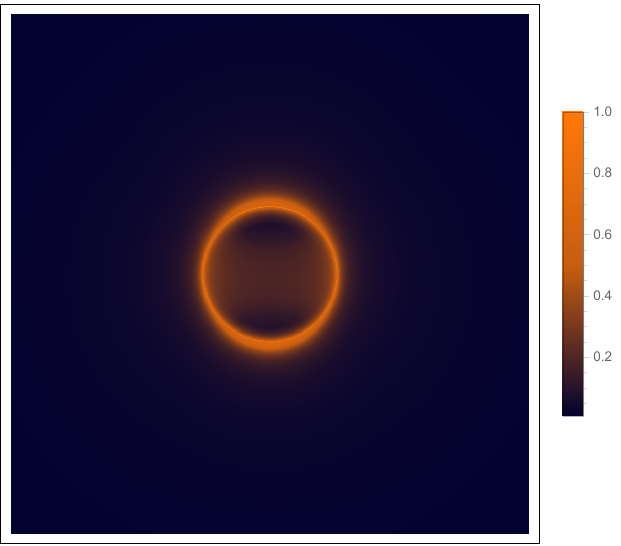}}
		\caption{Shadow images of a neutron star (NS) and a Schwarzschild black hole (BH) for isotropic and anisotropic emission in the RIAF model. The upper and lower rows correspond to viewing inclinations of $\theta = 0^\circ$ and $\theta =85^\circ$, respectively. Both objects have mass $M=1.764$. The dimensionless neutron-star model parameter is fixed at $k=-0.44$, and all other plotting parameters are held fixed.}
		\label{star vs hole}
	\end{figure}
	
	Figure~\ref{star vs hole} compares neutron star and Schwarzschild black hole images for nearly face-on and high-inclination views. We take $k=-0.44$ for the neutron star and set the mass of each object to $M=1.764$ in geometrized units. Equation~\eqref{eq:mass-radius} then gives a neutron star radius of $R=12.6$. From left to right, the columns show the neutron star with isotropic and anisotropic emission, followed by the black hole with the same two emission prescriptions. The observing frequency, observer distance, and field of view are the same in all panels. The reference radii of the accretion flows are $R$ for the neutron star and $2M$ for the black hole. Each image is normalized to its own peak intensity according to Eq.~\eqref{eq:s6-display}.
	
	Both objects exhibit a bright ring surrounding a central brightness depression. The nearly face-on images are approximately circularly symmetric, with faint emission along central lines of sight and a much brighter ring. At high inclination, foreground emission from the thick flow partially fills the central depression, and the ring brightness varies with azimuth. The left and right sides of the ring stand out for isotropic emission, whereas the upper and lower arcs are more prominent for anisotropic emission. The black-hole images also show diffuse central emission, with darker patches above and below the center at high inclination. These common features reflect the spatial distribution and radial motion of the thick flow, together with the angular dependence of synchrotron emission.
	
	The clearest differences between the two objects concern the size of the ring and its physical origin. For this equal-mass comparison, the impact parameter of a ray grazing the star is $b_R=14.849$, while the black hole critical impact parameter is $b_{\rm c}=9.166$. Their ratio is approximately $1.62$. On the common screen scale, the neutron star rim lies farther from the center and encloses a larger projected area. This ratio compares the geometric scales of the apparent stellar limb and the black hole critical curve. The positions and widths of the observed brightness peaks must be determined from the radiative transfer images. The neutron star has $R/M=7.14$, and its surface truncates emission paths that would otherwise extend farther inward. Its bright ring arises chiefly from direct emission in the flow near the surface along rays that undergo limited deflection.
	
	In the Schwarzschild black hole spacetime, rays can reach radii smaller than the neutron star radius. Scattered rays with impact parameters close to $b_{\rm c}$ can be strongly deflected near $r=3M$. They travel farther through the emitting medium and contribute higher-order images near the critical curve. The near-critical winding trajectories in Section~6 illustrate this mechanism. In Fig.~\ref{star vs hole}, the black hole ring is more compact overall, and a narrower bright structure is discernible in the nearly face-on view. These finite-resolution images include both direct and strongly lensed emission. Determining their relative contributions to the ring requires classifying the individual ray trajectories~\cite{GrallaHolzWald2019}.
	
	The boundary conditions also affect the interpretation of the central brightness depression. In the neutron-star model, the stellar surface occults part of the far-side flow, leaving foreground emission to determine the brightness inside the limb. For the black hole, the event horizon and the exterior photon effective potential together determine the capture region. Rays traced back along capture directions can still accumulate foreground emission before reaching the inner boundary. The apparent size of the dark region therefore depends on inclination, the distribution of emitting material, absorption, and the intensity mapping used for display.
	
	For thin-disk illumination, Ref.~\cite{FengEtAl2026} found the strongest emission and polarization near the stellar surface in neutron star images, and the strongest polarization near the photon ring in black-hole images. That equal-mass comparison also yielded different scales for the central occulted regions. The difference in ring scale found here is consistent with this picture. In a thick flow, emission is distributed throughout a volume along the line of sight and can substantially fill the center of the image. The redistribution of brightness at high inclination in a toroidal field is also similar to the RIAF results of Ref.~\cite{WangWangZeng2026}, indicating that the morphology depends on the accretion flow and magnetic field geometry.
	
	\section{Representative photon trajectories near neutron stars and black holes}
	\label{sec6}
	
	We trace null geodesics for the neutron-star model of Section~\ref{sec2} and for a Schwarzschild black hole. We terminate a ray when it reaches the stellar surface, is captured by the black hole, or leaves the computational domain of the accretion flow at $r_{out}=600$. The resulting trajectories help explain the differences between the images of the two objects. Similar ray-tracing methods are widely used to image relativistic accretion flows~\cite{narayan2021polarized,WangWangZeng2026}.
	
	\begin{figure}[htbp]
		\centering
		\begin{minipage}[b]{0.3\linewidth}
			\centering
			\includegraphics[width=\linewidth,height=0.3\textheight,keepaspectratio]{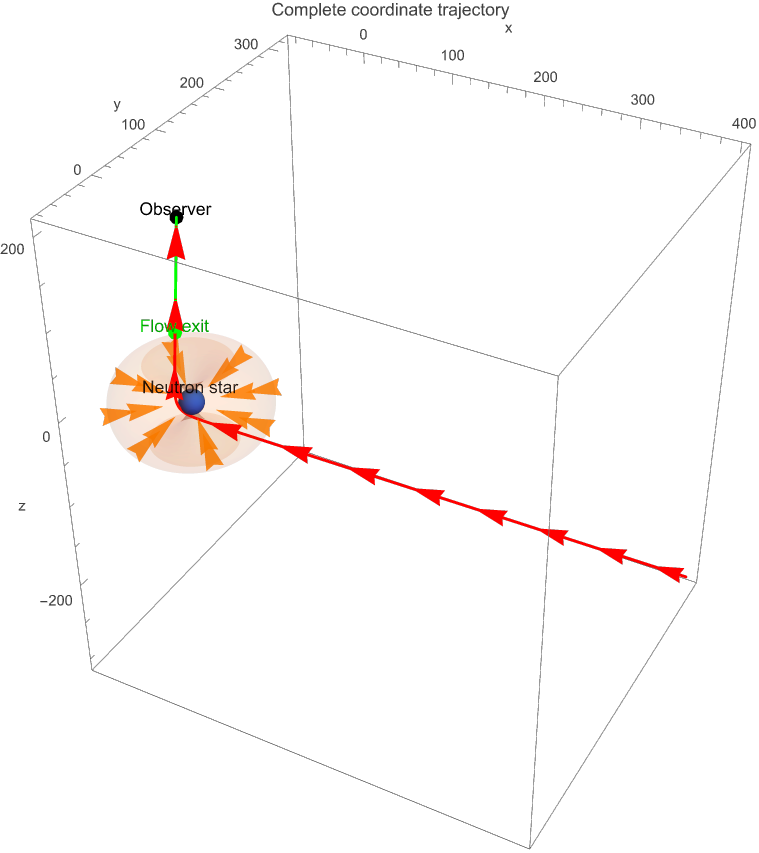}
			\par\vspace{2pt}{\footnotesize (a) $0^\circ$, full view}
		\end{minipage}\hfill
		\begin{minipage}[b]{0.3\linewidth}
			\centering
			\includegraphics[width=\linewidth,height=0.3\textheight,keepaspectratio]{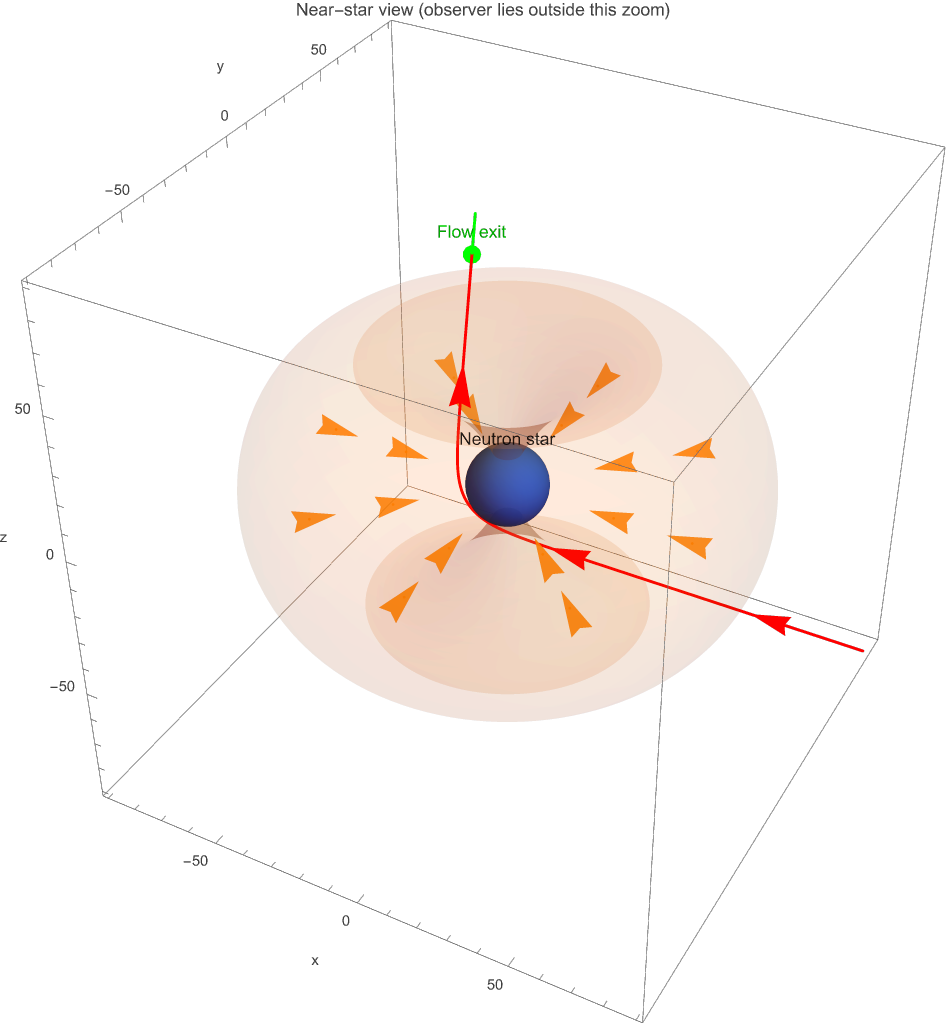}
			\par\vspace{2pt}{\footnotesize (b) $0^\circ$, close-up}
		\end{minipage}\hfill
		\begin{minipage}[b]{0.3\linewidth}
			\centering
			\includegraphics[width=\linewidth,height=0.3\textheight,keepaspectratio]{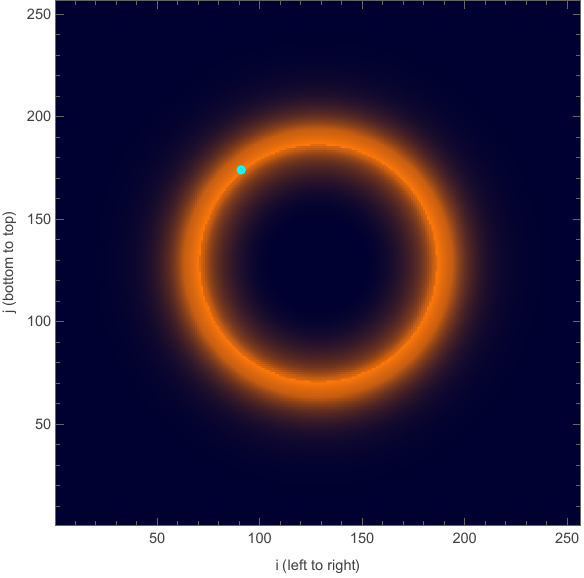}
			\par\vspace{2pt}{\footnotesize (c) $0^\circ$, pixel location}
		\end{minipage}\par\medskip
		\begin{minipage}[b]{0.3\linewidth}
			\centering
			\includegraphics[width=\linewidth,height=0.3\textheight,keepaspectratio]{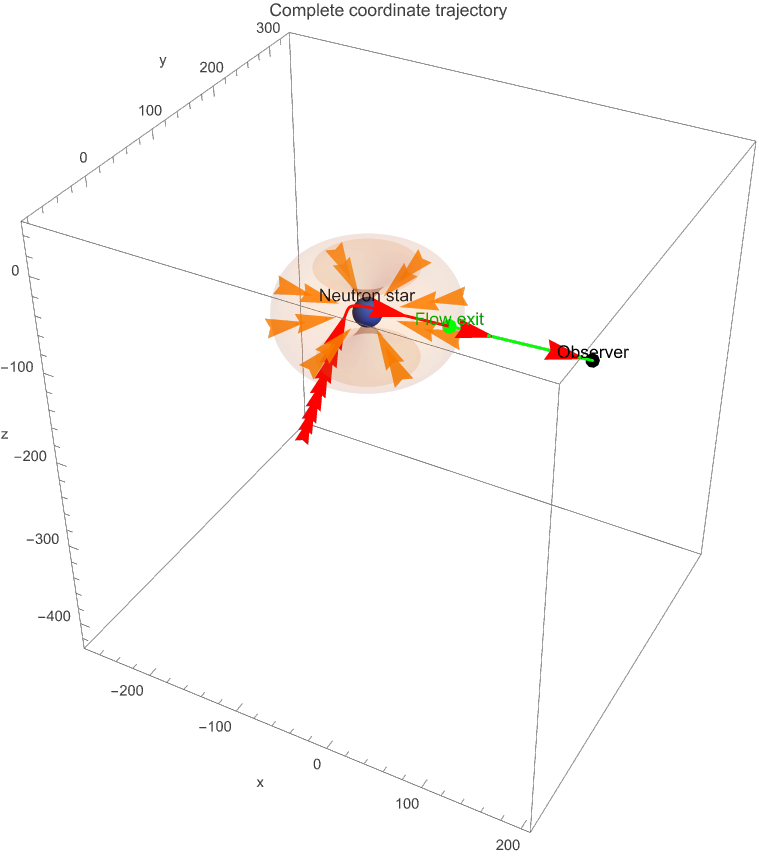}
			\par\vspace{2pt}{\footnotesize (d) $85^\circ$, full view}
		\end{minipage}\hfill
		\begin{minipage}[b]{0.3\linewidth}
			\centering
			\includegraphics[width=\linewidth,height=0.3\textheight,keepaspectratio]{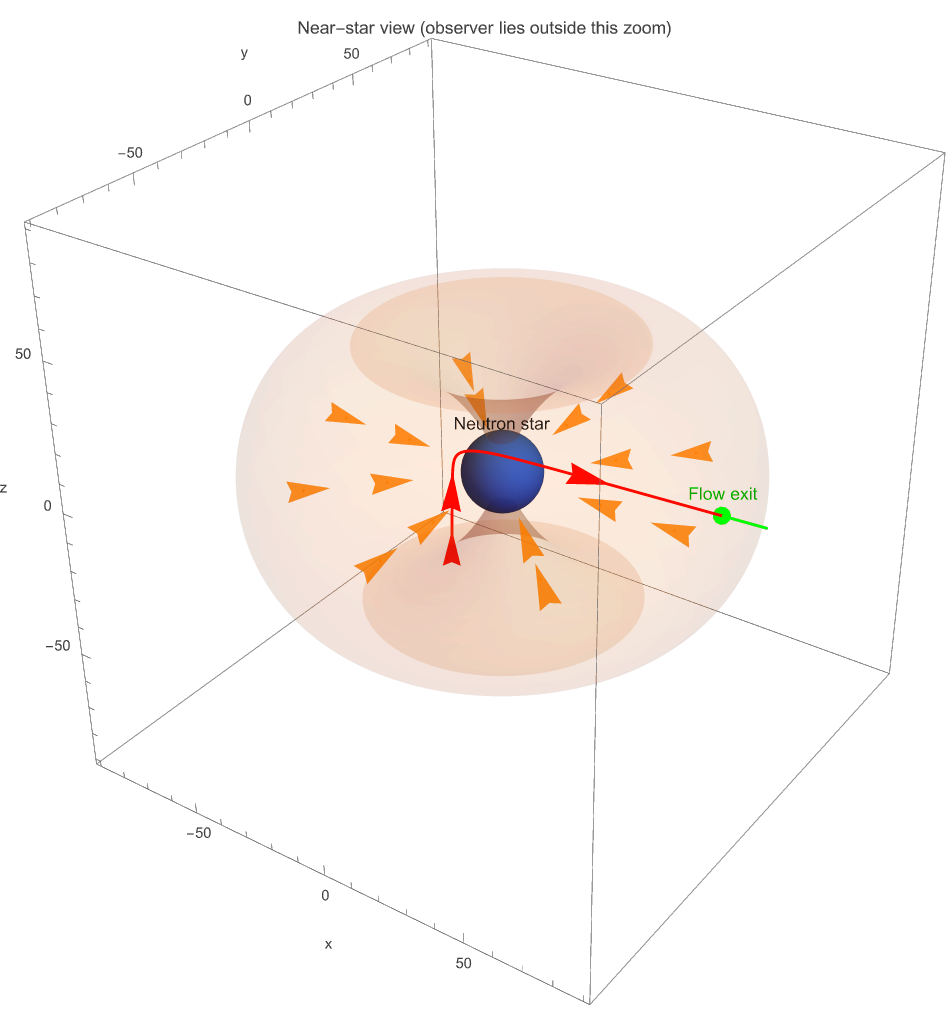}
			\par\vspace{2pt}{\footnotesize (e) $85^\circ$, close-up}
		\end{minipage}\hfill
		\begin{minipage}[b]{0.3\linewidth}
			\centering
			\includegraphics[width=\linewidth,height=0.3\textheight,keepaspectratio]{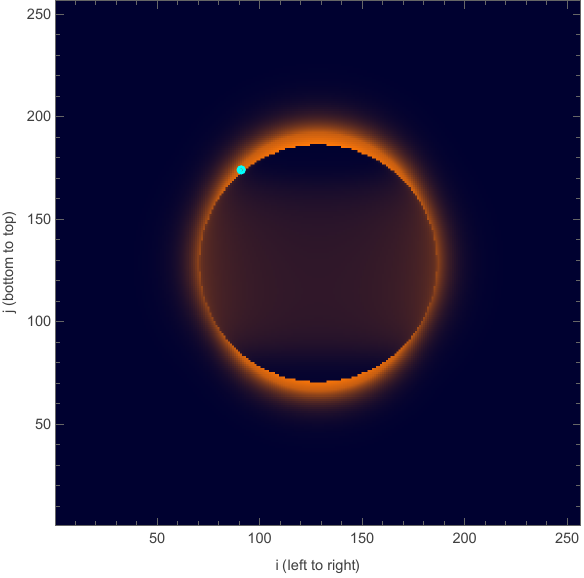}
			\par\vspace{2pt}{\footnotesize (f) $85^\circ$, pixel location}
		\end{minipage}
		\caption{A ray scattered outside the neutron star, traced from pixel \((i,j)=(91,174)\). The upper and lower rows correspond to viewing inclinations of \(\theta_{\rm obs}=0^\circ\) and \(85^\circ\), respectively. From left to right, each row shows the full trajectory, a close-up, and the pixel location in the image. The blue sphere represents the neutron star of mass \(M=2.3625\). The dimensionless model exponent is fixed at $k=-0.25$, and the other parameters are the same in both rows.}
		\label{s5:ns-scatter}
	\end{figure}
\begin{figure}[htbp]
		\centering
		\begin{minipage}[b]{0.3\linewidth}
			\centering
			\includegraphics[width=\linewidth,height=0.18\textheight,keepaspectratio]{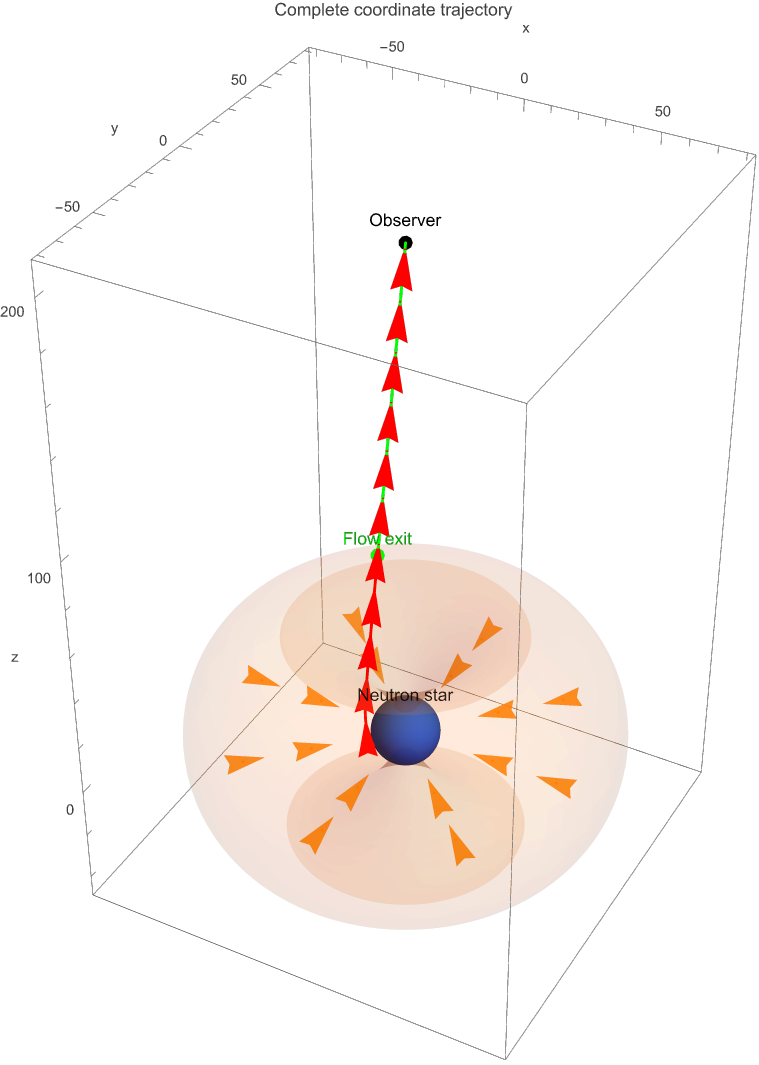}
			\par\vspace{2pt}{\footnotesize (a) $0^\circ$, full view}
		\end{minipage}\hfill
		\begin{minipage}[b]{0.3\linewidth}
			\centering
			\includegraphics[width=\linewidth,height=0.18\textheight,keepaspectratio]{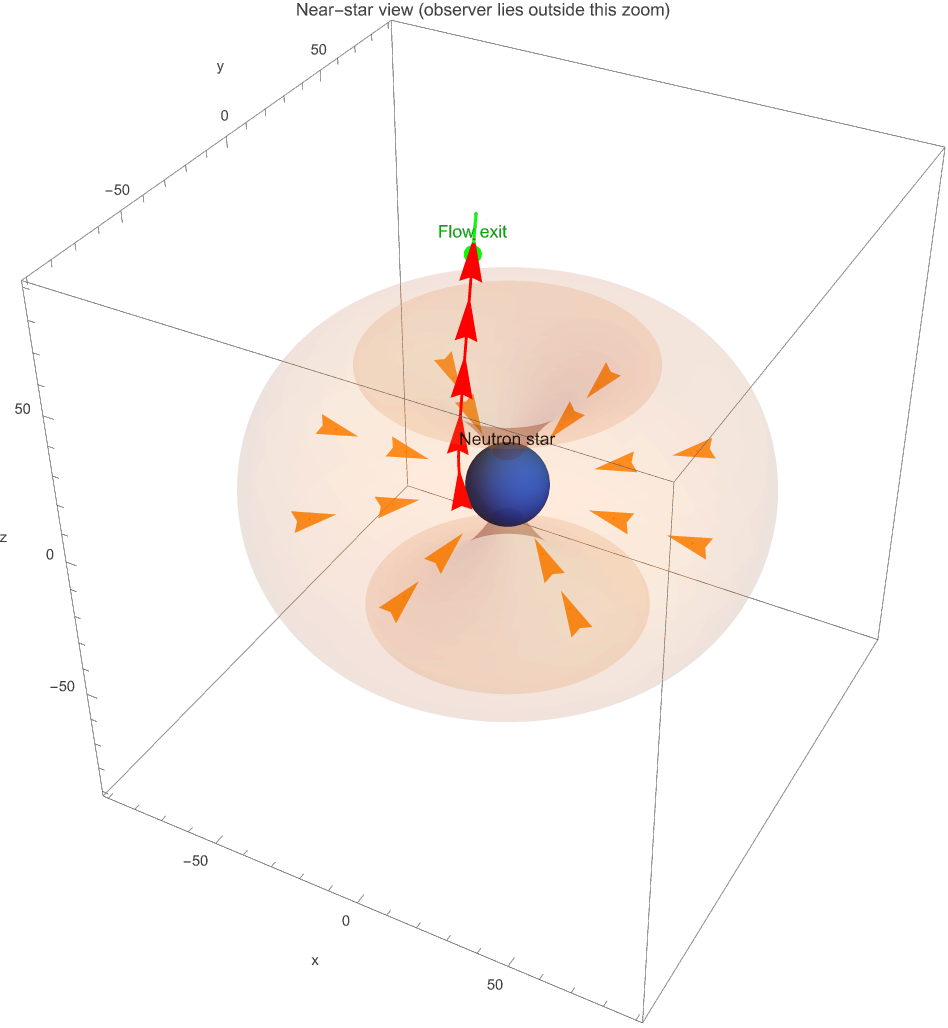}
			\par\vspace{2pt}{\footnotesize (b) $0^\circ$, close-up}
		\end{minipage}\hfill
		\begin{minipage}[b]{0.325\linewidth}
			\centering
			\includegraphics[width=\linewidth,height=0.18\textheight,keepaspectratio]{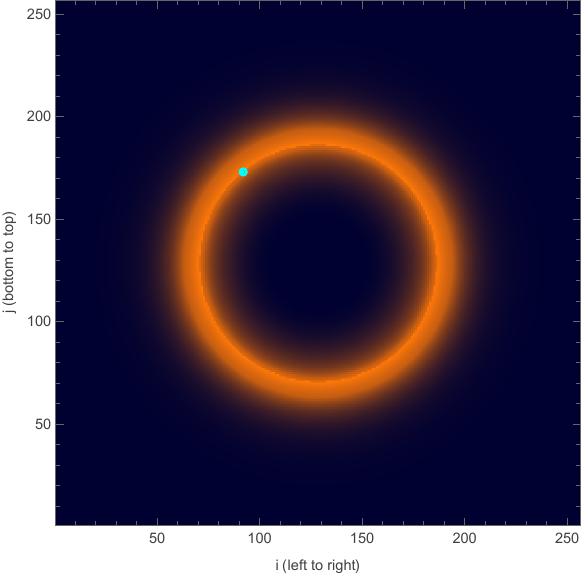}
			\par\vspace{2pt}{\footnotesize (c) $0^\circ$, pixel location}
		\end{minipage}\par\medskip
		\begin{minipage}[b]{0.3\linewidth}
			\centering
			\includegraphics[width=\linewidth,height=0.18\textheight,keepaspectratio]{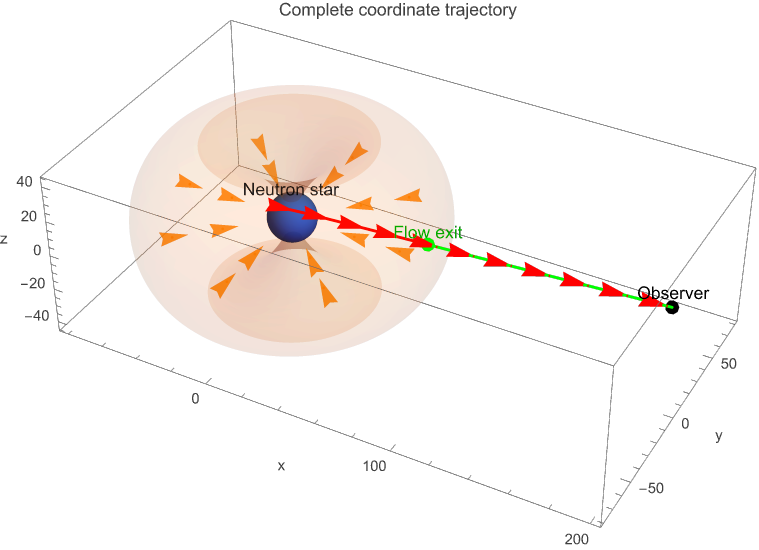}
			\par\vspace{2pt}{\footnotesize (d) $85^\circ$, full view}
		\end{minipage}\hfill
		\begin{minipage}[b]{0.3\linewidth}
			\centering
			\includegraphics[width=\linewidth,height=0.18\textheight,keepaspectratio]{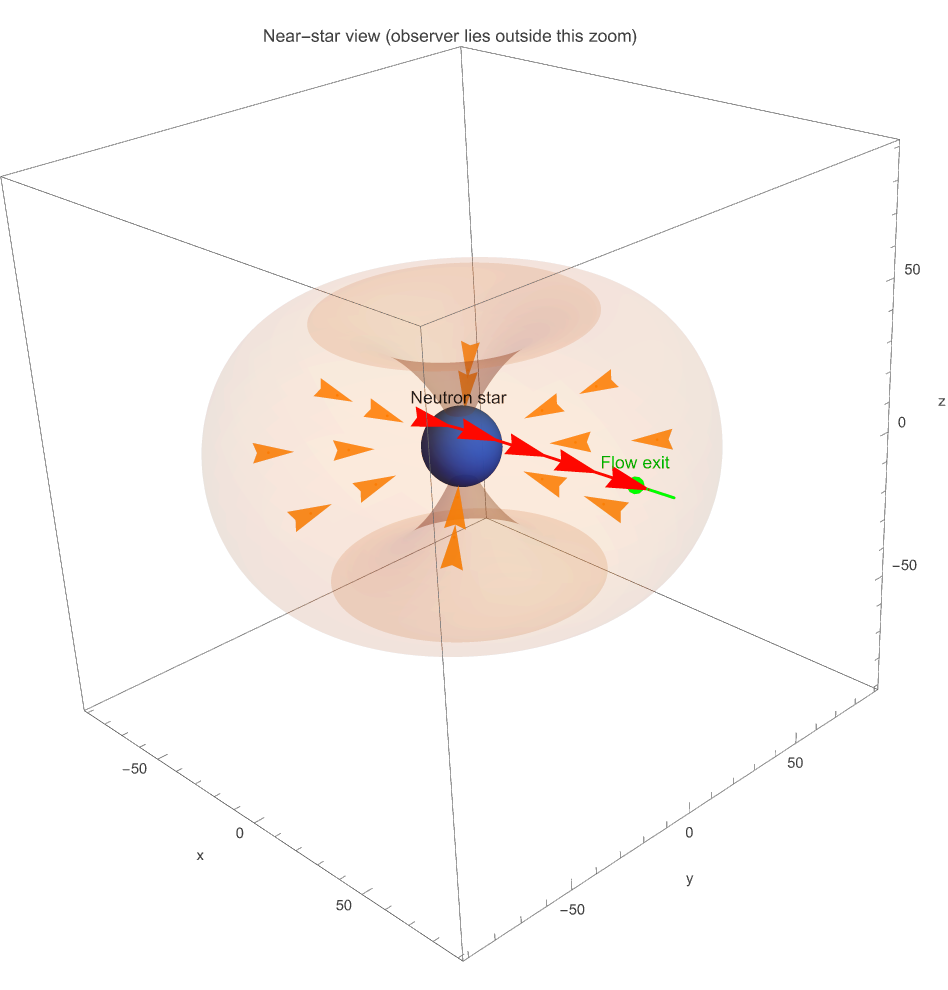}
			\par\vspace{2pt}{\footnotesize (e) $85^\circ$, close-up}
		\end{minipage}\hfill
		\begin{minipage}[b]{0.3\linewidth}
			\centering
			\includegraphics[width=\linewidth,height=0.18\textheight,keepaspectratio]{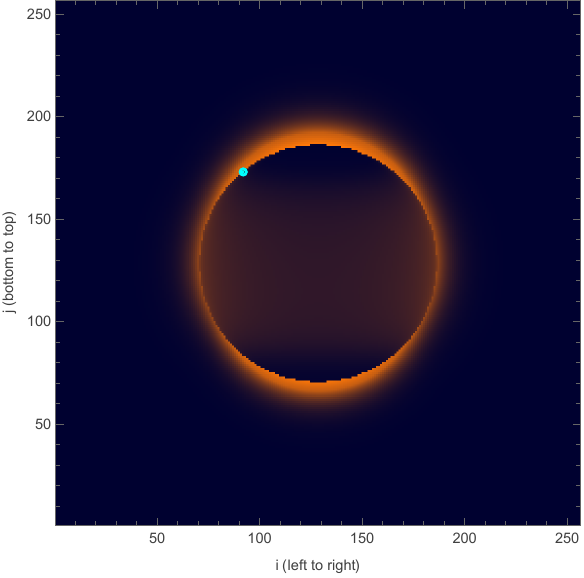}
			\par\vspace{2pt}{\footnotesize (f) $85^\circ$, pixel location}
		\end{minipage}
		\caption{A ray that terminates at the numerical boundary near the neutron-star surface when traced backward from pixel \((i,j)=(92,173)\). The layout and plotting conventions follow Figure~\ref{s5:ns-scatter}.}
		\label{s5:ns-boundary}
	\end{figure}
\begin{figure}[htbp]
		\centering
		\begin{minipage}[b]{0.3\linewidth}
			\centering
			\includegraphics[width=\linewidth,height=0.18\textheight,keepaspectratio]{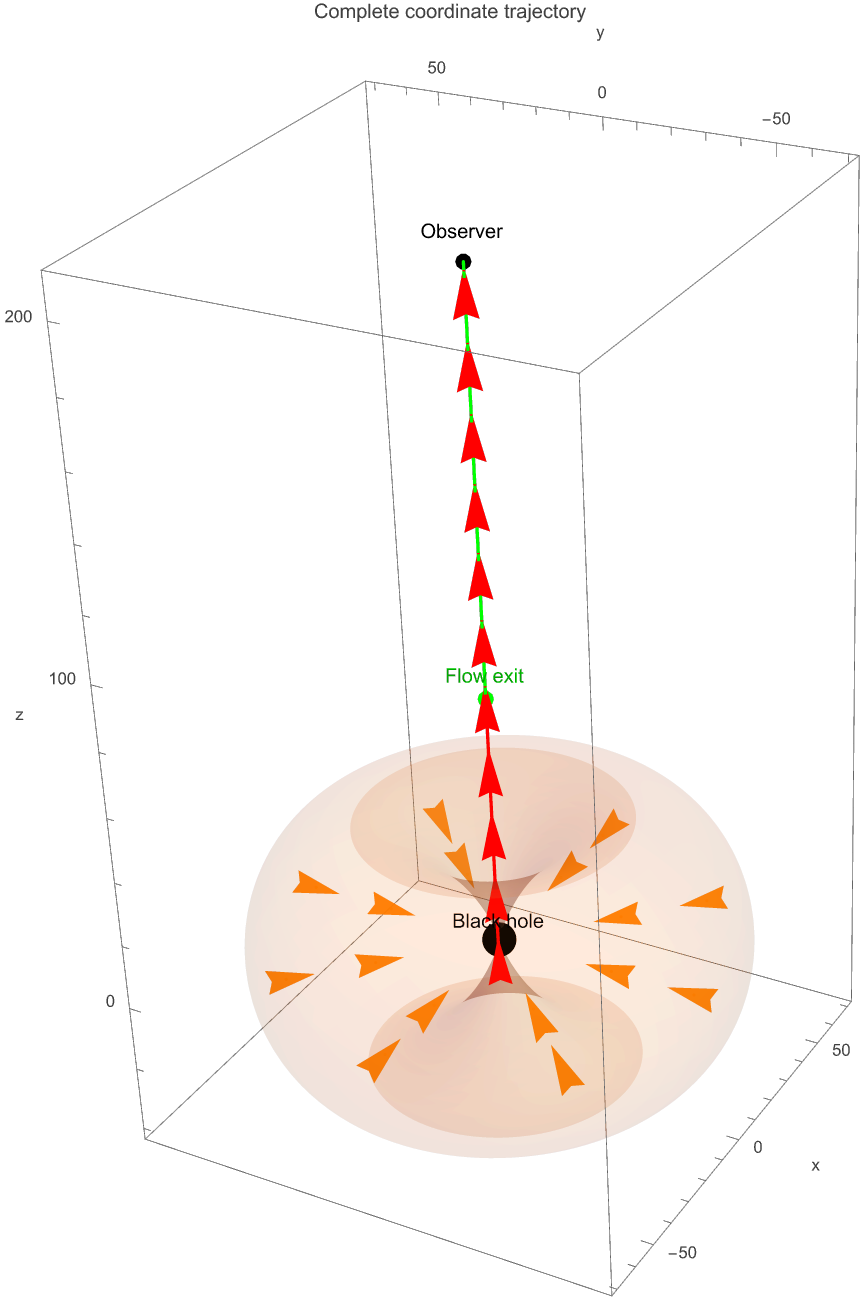}
			\par\vspace{2pt}{\footnotesize (a) $0^\circ$, full view}
		\end{minipage}\hfill
		\begin{minipage}[b]{0.3\linewidth}
			\centering
			\includegraphics[width=\linewidth,height=0.18\textheight,keepaspectratio]{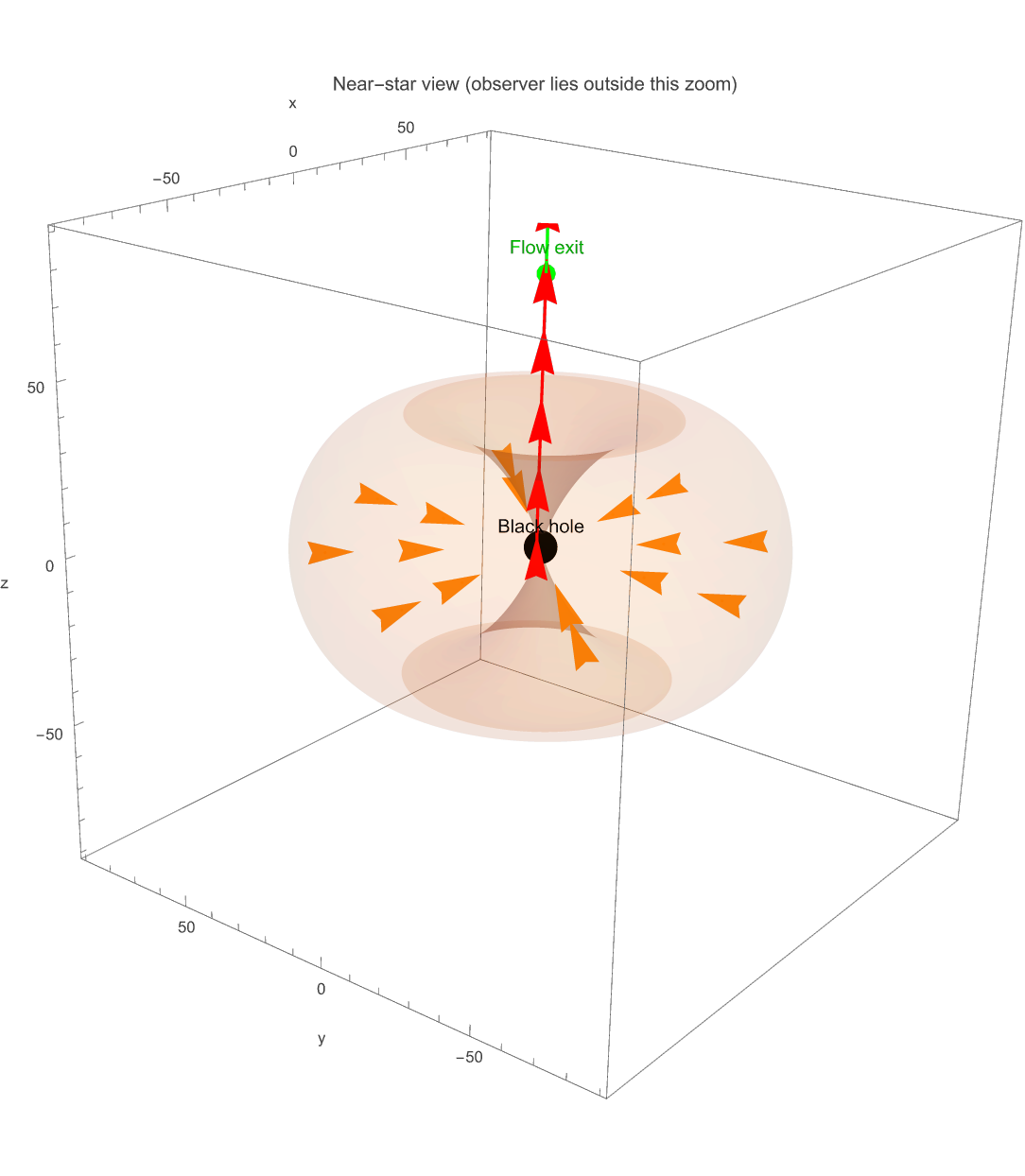}
			\par\vspace{2pt}{\footnotesize (b) $0^\circ$, close-up}
		\end{minipage}\hfill
		\begin{minipage}[b]{0.3\linewidth}
			\centering
			\includegraphics[width=\linewidth,height=0.18\textheight,keepaspectratio]{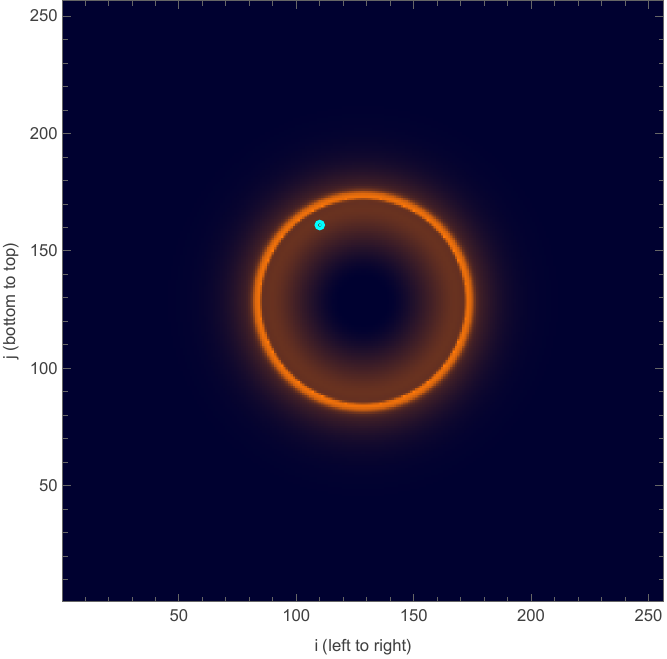}
			\par\vspace{2pt}{\footnotesize (c) $0^\circ$, pixel location}
		\end{minipage}\par\medskip
		\begin{minipage}[b]{0.3\linewidth}
			\centering
			\includegraphics[width=\linewidth,height=0.18\textheight,keepaspectratio]{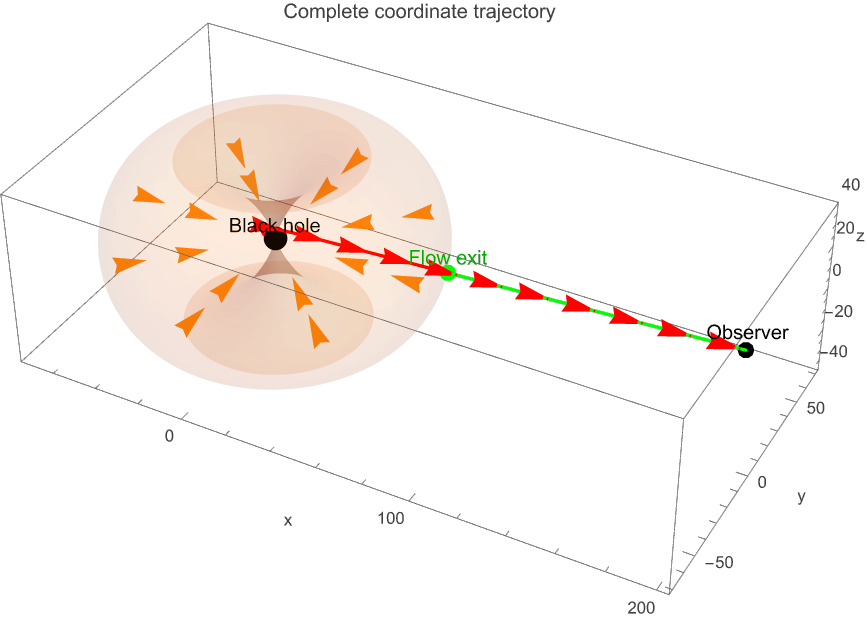}
			\par\vspace{2pt}{\footnotesize (d) $85^\circ$, full view}
		\end{minipage}\hfill
		\begin{minipage}[b]{0.3\linewidth}
			\centering
			\includegraphics[width=\linewidth,height=0.18\textheight,keepaspectratio]{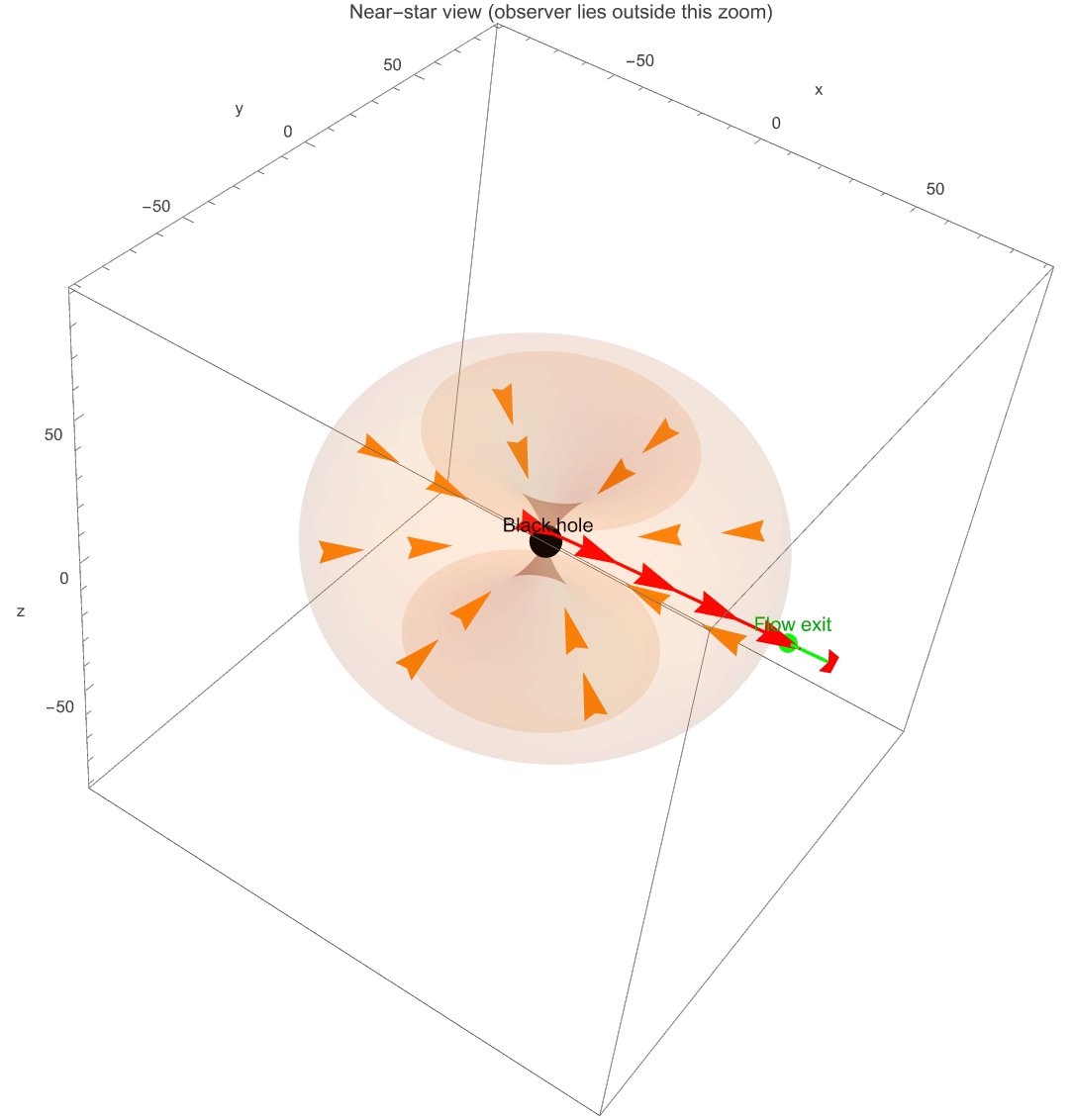}
			\par\vspace{2pt}{\footnotesize (e) $85^\circ$, close-up}
		\end{minipage}\hfill
		\begin{minipage}[b]{0.3\linewidth}
			\centering
			\includegraphics[width=\linewidth,height=0.18\textheight,keepaspectratio]{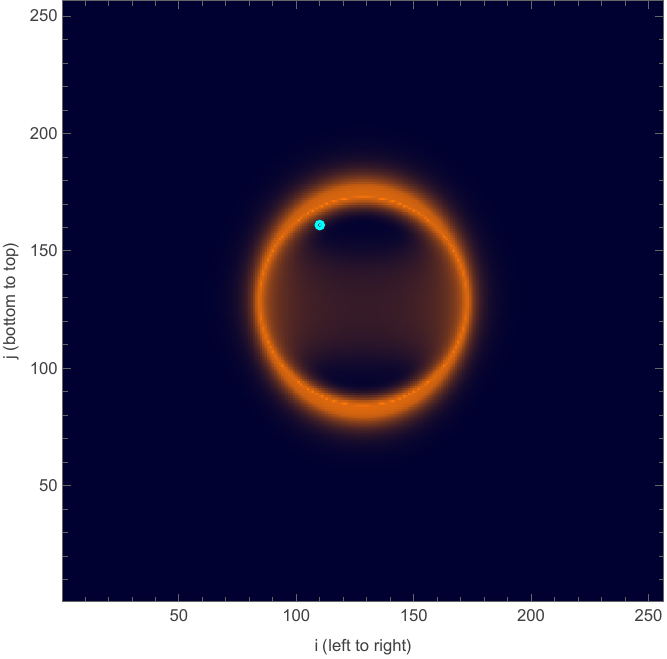}
			\par\vspace{2pt}{\footnotesize (f) $85^\circ$, pixel location}
		\end{minipage}
		\caption{A capture trajectory for a Schwarzschild black hole, traced from pixel \((i,j)=(110,161)\). The panel layout follows Figure~\ref{s5:ns-scatter}. The black sphere marks the event horizon of the Schwarzschild black hole of mass \(M=2.3625\).}
		\label{s5:bh-inner}
	\end{figure}
\begin{figure}[htbp]
		\centering
		\begin{minipage}[b]{0.3\linewidth}
			\centering
			\includegraphics[width=\linewidth,height=0.18\textheight,keepaspectratio]{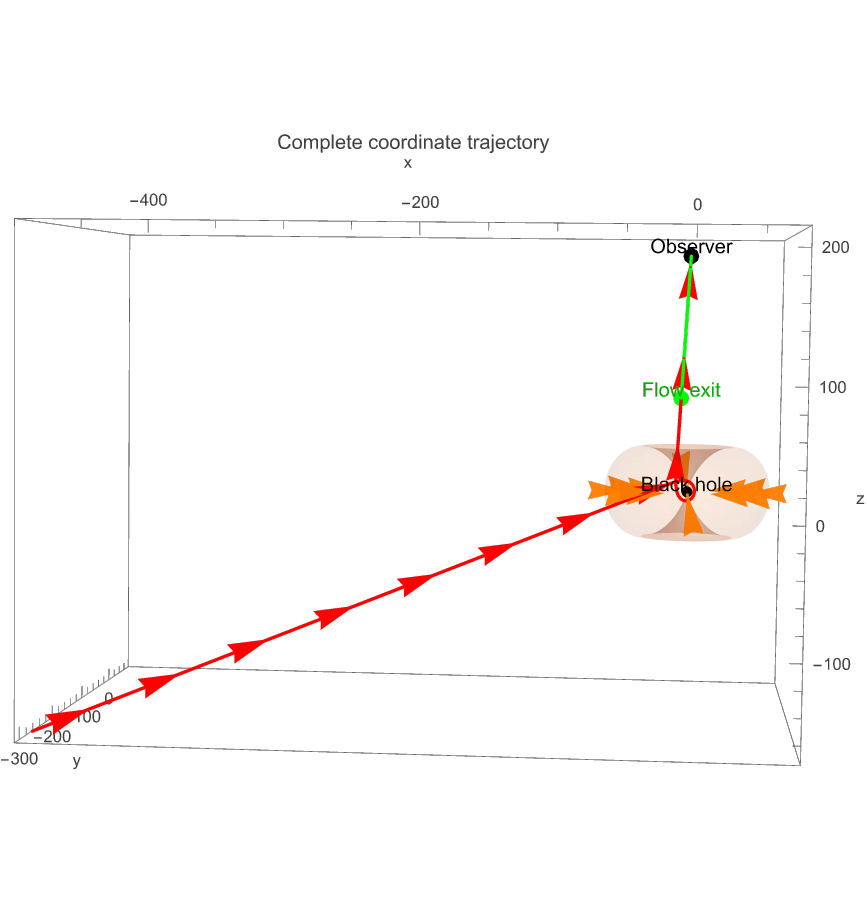}
			\par\vspace{2pt}{\footnotesize (a) $0^\circ$, full view}
		\end{minipage}\hfill
		\begin{minipage}[b]{0.3\linewidth}
			\centering
			\includegraphics[width=\linewidth,height=0.18\textheight,keepaspectratio]{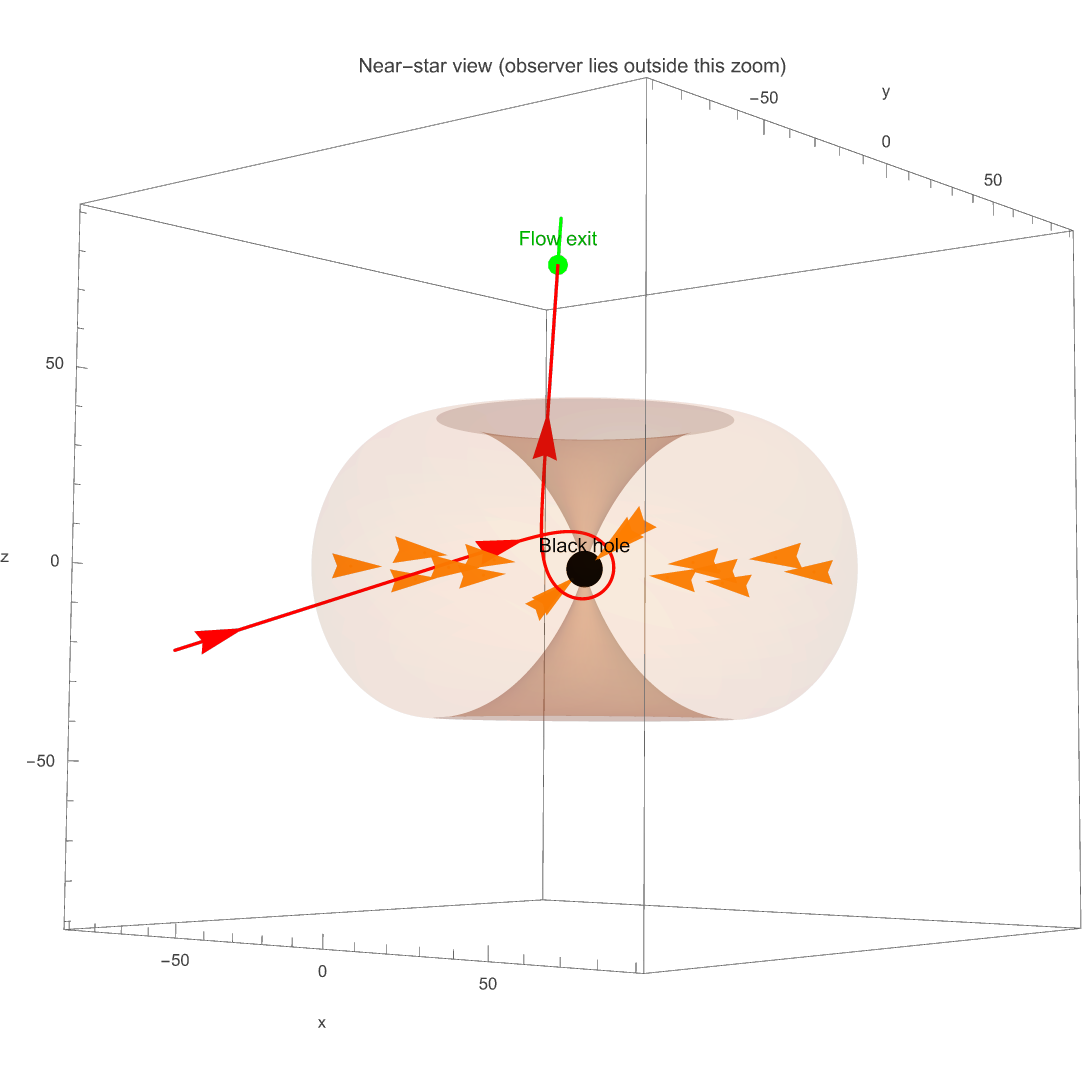}
			\par\vspace{2pt}{\footnotesize (b) $0^\circ$, close-up}
		\end{minipage}\hfill
		\begin{minipage}[b]{0.3\linewidth}
			\centering
			\includegraphics[width=\linewidth,height=0.18\textheight,keepaspectratio]{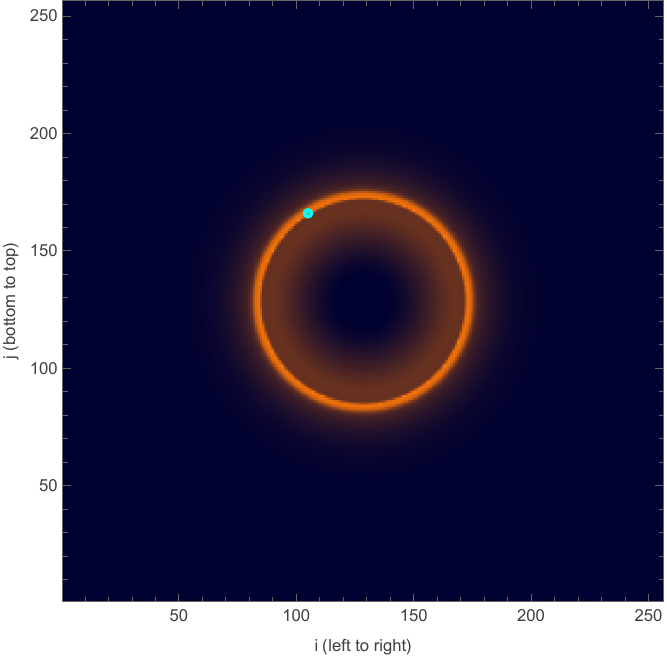}
			\par\vspace{2pt}{\footnotesize (c) $0^\circ$, pixel location}
		\end{minipage}\par\medskip
		\begin{minipage}[b]{0.3\linewidth}
			\centering
			\includegraphics[width=\linewidth,height=0.18\textheight,keepaspectratio]{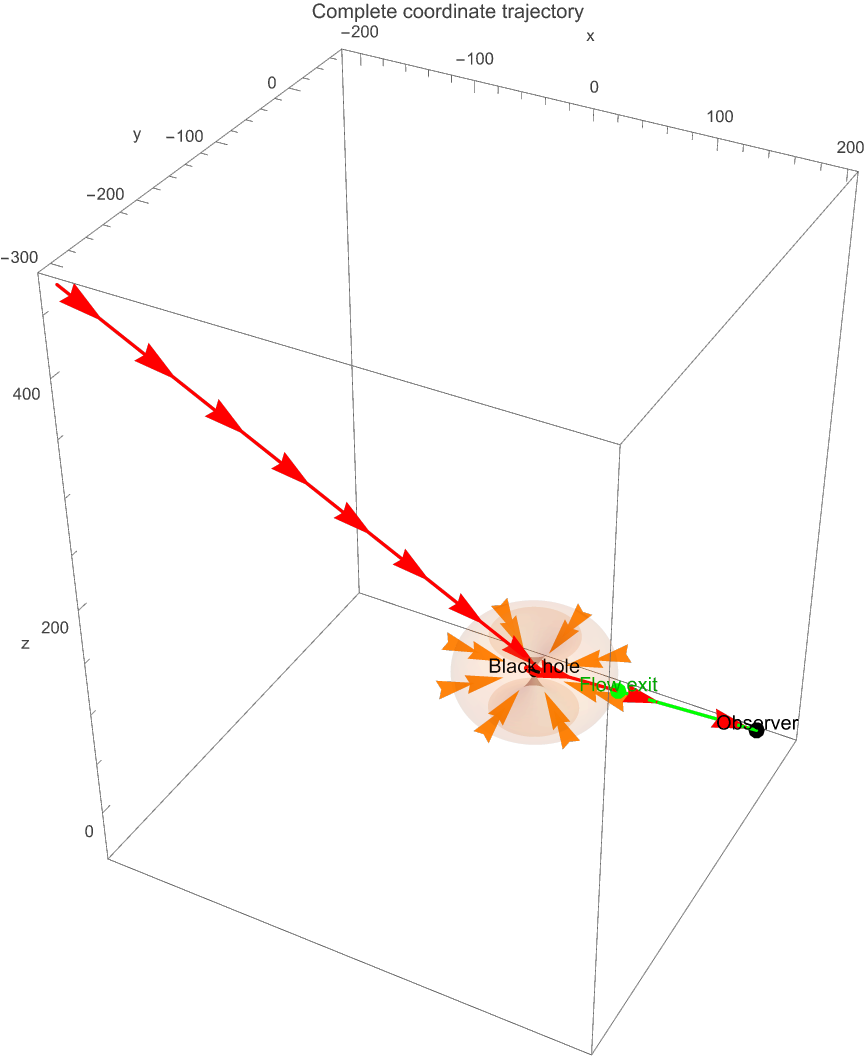}
			\par\vspace{2pt}{\footnotesize (d) $85^\circ$, full view}
		\end{minipage}\hfill
		\begin{minipage}[b]{0.3\linewidth}
			\centering
			\includegraphics[width=\linewidth,height=0.18\textheight,keepaspectratio]{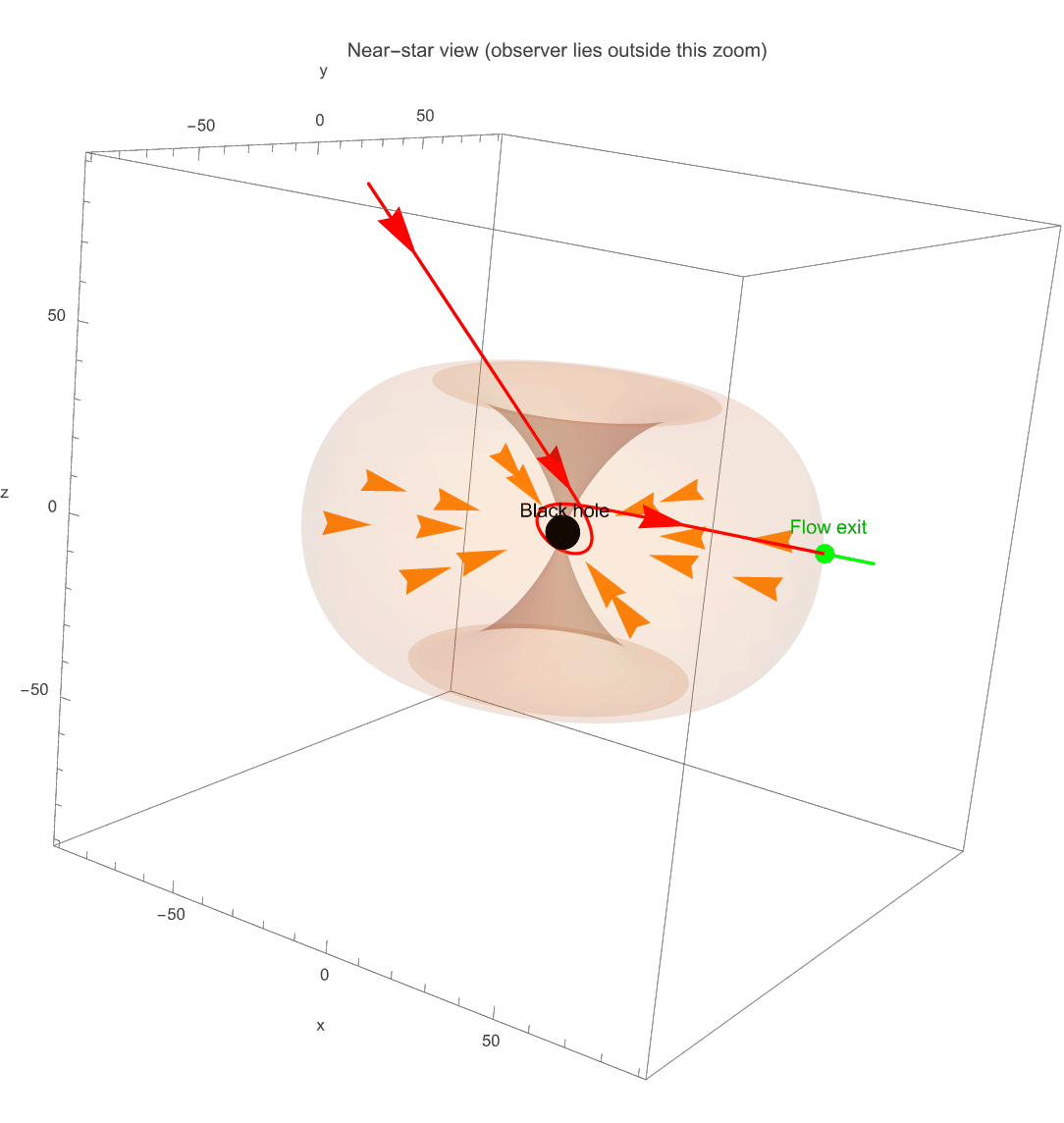}
			\par\vspace{2pt}{\footnotesize (e) $85^\circ$, close-up}
		\end{minipage}\hfill
		\begin{minipage}[b]{0.3\linewidth}
			\centering
			\includegraphics[width=\linewidth,height=0.18\textheight,keepaspectratio]{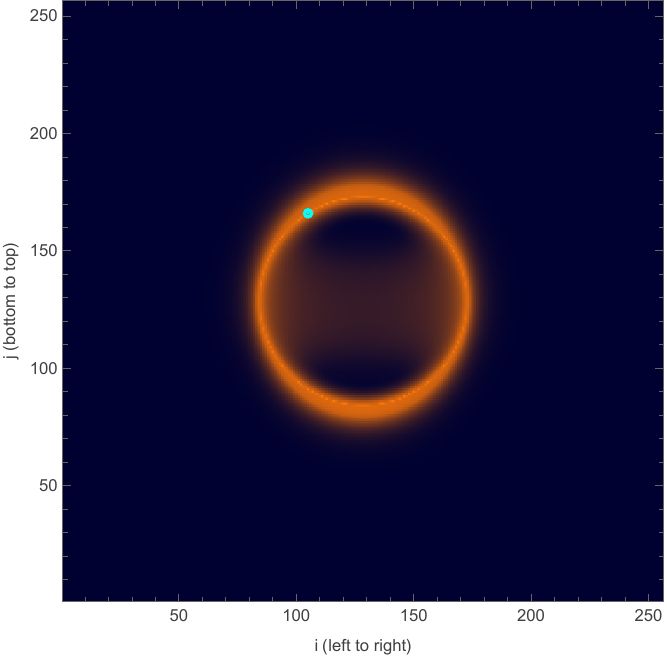}
			\par\vspace{2pt}{\footnotesize (f) $85^\circ$, pixel location}
		\end{minipage}
		\caption{A near-critical scattered ray that winds around the Schwarzschild black hole, traced from pixel \((i,j)=(105,166)\). The layout and plotting conventions follow Figure~\ref{s5:bh-inner}.}
		\label{s5:bh-winding}
	\end{figure}

	Figures~\ref{s5:ns-scatter}, \ref{s5:ns-boundary}, \ref{s5:bh-inner}, and~\ref{s5:bh-winding} show photon trajectories near the model neutron star and the Schwarzschild black hole for lines of sight along the symmetry axis of the accretion flow (\(0^\circ\)) and close to the equatorial plane (\(85^\circ\)). Each row corresponds to one image pixel. The three columns show the full spatial trajectory, a close-up near the central object, and the selected pixel on the observer's screen. In the first two columns, we plot the trajectories in the coordinates \(x=r\sin\theta\cos\phi\), \(y=r\sin\theta\sin\phi\), and \(z=r\cos\theta\). Red arrows point along the ray toward the observer. The green marker indicates where a photon traveling toward the observer leaves the emitting region for the last time. The translucent orange surfaces schematically depict constant-density surfaces in the accretion flow. Their extent is illustrative. Orange arrows show the direction of infall.
	
	We compute these trajectories by backward ray tracing~\cite{Vincent2011}. Each red curve represents a family of photons with the same impact parameter $b$. Photons emitted at different points along the curve in the local tangent direction follow the remaining portion of the same path to the observer. For example, the ray in Figure~\ref{s5:bh-inner} has impact parameter $b=10.420$ (Table~\ref{tab:s5-pixels}). The critical value is $b_{c} = 3\sqrt{3}M=12.276$. Since $b<b_c$, the black hole would capture a photon incident from infinity along this trajectory. Photons emitted outward along the ray by accreting material between the horizon and the observer can still escape to the observer. The red curve in Figure~\ref{s5:bh-inner} thus superposes the paths of photons emitted outside the horizon.
	
	\begin{table}[htbp]
		\centering
		\caption{Impact parameters of the selected rays and their endpoints when traced backward from the observer.}
		\label{tab:s5-pixels}
		\begin{tabular}{ccccc}
			\toprule
			Object & Pixel \((i,j)\) & \(b\) &
			Ray endpoint & Figure \\
			\midrule
			Neutron star & \((91,174)\) & 16.413 & Outer boundary & \ref{s5:ns-scatter}\\
			Neutron star & \((92,173)\) & 16.022 & Numerical boundary outside surface & \ref{s5:ns-boundary}\\
			Black hole & \((110,161)\) & 10.420 & Numerical boundary outside horizon & \ref{s5:bh-inner}\\
			Black hole & \((105,166)\) & 12.328 & Outer boundary & \ref{s5:bh-winding}\\
			\bottomrule
		\end{tabular}
	\end{table}
	
	Figure~\ref{s5:ns-scatter} shows a ray scattered outside the neutron star. A photon arriving from large radii can undergo substantial deflection near the star before reaching the observer, illustrating the gravitational lensing produced by a neutron star as well as by a black hole.
	
	The ray in Figure~\ref{s5:ns-boundary} terminates near the stellar surface when traced backward. Photons can reach the observer along this path from accreting material between the star and the observer. Young neutron stars formed in supernovae are typically hot and can emit thermal radiation from their surfaces~\cite{HoHeinke2009,Potekhin2014}. Here we assume a nonemitting surface. We leave the inclusion of intrinsic stellar emission to future work.
	
	Figure~\ref{s5:bh-inner} shows a capture trajectory for the Schwarzschild black hole. A photon incident from large radii with an impact parameter below $b_c$ is captured. Photons emitted toward the observer along the same ray by the intervening accretion flow can reach the observer.
	
	Figure~\ref{s5:bh-winding} shows a higher-order trajectory around the Schwarzschild black hole. A photon arriving from large radii winds around the black hole more than once before reaching the observer, illustrating the stronger gravitational lensing possible in the black-hole model.
	
	In both models, Schwarzschild curvature deflects rays in the exterior spacetime. Rays with the same direction and impact parameter obey the same orbit equation throughout the region accessible in both models. The difference lies in the range of radii the rays can reach. The surface of the neutron star considered here lies outside \(3M\) and blocks access to the peak of the photon effective potential. In the black-hole model, rays can travel inside the neutron-star radius \(R_{\rm NS}\), where they can undergo strong near-critical deflection around \(3M\) or continue inward toward the horizon.
	
	Changing the inclination from \(0^\circ\) to \(85^\circ\) changes the observer's line of sight relative to the equatorial plane of the accretion flow. In a spherically symmetric spacetime, trajectories with the same impact parameter are related by rotations. The effective potential, turning radius, critical impact parameter for capture, and apparent size of the occulting stellar surface are therefore independent of inclination. In an axisymmetric accretion flow, however, changing the inclination changes the density and temperature sampled along the ray, the projected fluid velocity, and the angle between the ray and the magnetic field. The right-hand panels accordingly show a nearly circular bright ring at low inclination and a different balance between emission from the rim and from the interior at high inclination.
	
	\section{Summary and discussion}
	\label{sec7}
	
	We used the analytic solution of Solanki and Thakore for a static, spherically symmetric neutron star with anisotropic pressure to study its appearance when illuminated by a geometrically thick accretion flow. We compared the resulting images with those of a Schwarzschild black hole of the same mass. Matching the interior and exterior solutions at the stellar surface fixes mass--radius relation. In the exterior spacetime, we modeled a radially infalling, radiatively inefficient accretion flow in which the electron number density and temperature follow radial power laws and the density has a Gaussian vertical profile~\cite{YuanNarayan2014}. We included thermal synchrotron emission and absorption in the relativistic radiative transfer along null geodesics to compute total-intensity images and horizontal and vertical intensity profiles at an observing frequency of $230\,\mathrm{GHz}$~\cite{Mahadevan:1996cc,YounsiWuFuerst2012}. We examined how the images depend on the stellar structure parameter $k$, the viewing inclination, and the angular distribution of synchrotron emission. Representative photon trajectories illustrate how the brightness edge and the central brightness depression form.
	
	In the parameter scan at fixed $R=12.6$ and $p_0=0.09$, increasing $k$ from $-0.44$ to $-0.34$ and then to $-0.25$ gives compactnesses $M/R$ of $0.140$, $0.165$, and $0.1875$, respectively, through the matching condition $M=(1+k)R/4$. For rays that graze the stellar surface, Eq.~\eqref{eq:s6-grazing-impact} gives
	\[
	b_R=\frac{R}{\sqrt{1-2M/R}}
	=R\sqrt{\frac{2}{1-k}},
	\]
	yielding impact parameters of approximately $14.85$, $15.39$, and $15.94$, respectively. This increase is consistent with the outward shift of the brightness edge in the images and of the peaks in the intensity profiles. Rays traced backward within the apparent stellar limb terminate at the inner boundary, while rays that skim the surface and return to large radii can accumulate emission on both sides of the turning point. The resulting change in the emitting path produces a steep brightness gradient near the apparent limb. In this sequence, the mass and compactness vary together at fixed radius. The emissivity distribution, frequency shifts, and absorption also affect the positions and widths of the intensity peaks.
	
	The viewing inclination primarily determines which parts of the thick accretion flow the rays sample. For a nearly face-on view, the image is approximately circularly symmetric. The central line of sight passes through the low-density polar region, producing a pronounced contrast between the bright ring and the faint central emission. As the inclination increases, the foreground accretion flow contributes more emission within the apparent stellar limb, partially filling the central depression. The brightness around the ring then varies appreciably with azimuth. The horizontal profiles remain approximately left--right symmetric at all inclinations considered. The vertical profiles develop a top--bottom asymmetry at intermediate inclinations and approach symmetry again for a nearly edge-on view. These trends are consistent with a radially infalling flow that is axisymmetric and reflection-symmetric about the equatorial plane. In a spherically symmetric spacetime, the apparent size of the occulting stellar surface is independent of inclination. The brightness distribution also depends on the fluid density, the line-of-sight velocity, and the parts of each path obscured by the star.
	
	Including the angular dependence of synchrotron emission makes the upper and lower arcs more prominent at high inclinations and reduces the relative brightness of the left and right sides of the ring. This azimuthal redistribution is consistent with thermal synchrotron emission in a toroidal magnetic field. The local emissivity depends on the angle between the photon propagation direction and the magnetic field in the fluid rest frame, with emission suppressed along directions close to the field~\cite{Mahadevan:1996cc,Dexter2016}. For a nearly face-on view, the rays are approximately perpendicular to the toroidal field, and the image remains nearly circularly symmetric. Wang et al. found a similar redistribution of brightness at high inclinations in their images of thick accretion flows~\cite{WangWangZeng2026}. The azimuthal locations of the bright arcs and the spatial extent of the bright regions thus carry information about both the magnetic field geometry and the angular dependence of the emission. Their interpretation depends on the accretion-flow model.
	
	The equal-mass comparison illustrates how occultation by the stellar surface and photon capture by the black hole affect the images. For the neutron star with $M=1.764$ and $k=-0.44$, the radius satisfies $R/M=7.14$, and the apparent stellar limb lies at $b_R=14.849$. The Schwarzschild black hole of the same mass has a critical impact parameter $b_c=3\sqrt{3}M=9.166$, giving a ratio of approximately $1.62$ between the two geometric scales. This difference accounts for the larger radius of the neutron-star brightness edge when the images are displayed on the same screen scale. All neutron-star models considered here satisfy $R>3M$, placing the Schwarzschild photon orbit outside the accessible exterior domain and precluding near-critical rays from executing multiple orbits there. Scattered rays near the black hole can approach $r=3M$, undergo strong deflection, and contribute to higher-order images near the critical curve. At finite resolution, the bright ring contains both direct and lensed emission. Quantifying their contributions requires measuring the winding of individual rays~\cite{GrallaHolzWald2019}. The factor of $1.62$ refers to the ratio of geometric scales. The ratio of the radii at which the image intensities peak must be measured separately from the radiative transfer results.
	
	The physical interpretation of these results depends on the adopted surface boundary condition. We treated the neutron-star surface as absorbing, so the residual brightness within the apparent stellar limb comes from the foreground accretion flow. For thin-disk illumination, Feng et al. found strong emission and polarization near the stellar surface, providing a point of comparison for surface features under different illumination geometries~\cite{FengEtAl2026}. In our model, the thick flow emits throughout its volume along the line of sight, making the central brightness more sensitive to the inclination and the distribution of the emitting material. Moreover, the total mass uniquely determines the spherically symmetric vacuum exterior. At fixed $M$, $R$, exterior flow, and radiative boundary conditions, exterior images are therefore degenerate with respect to the internal pressure parameter $p_0$.
	
	For quantitative brightness comparisons, each image and its profiles were normalized to that image's peak intensity and displayed using a monotonic nonlinear transformation. This procedure preserves the ordering of intensities and the locations of extrema within each image while making faint emission more visible. Comparisons of absolute specific intensity, total flux, or absorption effects across images require the original linear intensity data.
	
	Future models could include thermal emission from the neutron-star surface, reprocessing of accretion energy, and the effects of the boundary layer and magnetosphere on the flow. These extensions would allow us to test how the absorbing-surface approximation affects the central brightness and the features near the apparent limb. The model could also incorporate stellar rotation, accretion flows with angular momentum, and more general magnetic field geometries. The total-intensity calculation could be extended to polarized radiative transfer with Faraday rotation and conversion~\cite{Dexter2016}. Combining multifrequency intensity images with polarization information at a common radiative normalization and angular scale would allow us to assess how the position of the brightness edge, the azimuthal brightness distribution, and the polarization structure jointly constrain the stellar compactness, magnetic field geometry, and surface boundary condition.
	
	\section*{Acknowledgments}
	
	\noindent
	This work was supported by the National Natural Science Foundation of China (Grant Nos. 12375043 and 12575069), the Chongqing Normal University Fund Project (Grant No. 26XLB001), the Natural Science Foundation of Chongqing (Grant No. CSTB2026NSCQ-GPX1302), and the Science and Technology Research Program of the Chongqing Municipal Education Commission (Grant Nos. KJZDK-202600503 and KJQN-202603305).
	
	\bibliographystyle{JHEP} 
	\bibliography{reference} 
	
\end{document}